\documentclass[11pt]{article}

\usepackage[T1]{fontenc}
\usepackage[full]{textcomp}
\usepackage[american]{babel}
\usepackage{mathtools,amsthm}

\usepackage{mathpazo}
\usepackage[letterpaper,top=1in,bottom=1in,left=1in,right=1in]{geometry}
\usepackage{newpxtext}
\usepackage[varg,bigdelims]{newpxmath}
\usepackage[scr=rsfso]{mathalfa}
\usepackage{bm,microtype}
\let\mathbb\varmathbb
\usepackage[dvipsnames]{xcolor}
\usepackage{booktabs,array,enumitem,mdframed,caption,xparse,needspace}
\usepackage[pagebackref,colorlinks=true,urlcolor=blue,linkcolor=blue,citecolor=OliveGreen]{hyperref}
\usepackage[capitalise,nameinlink]{cleveref}
\crefname{lemma}{Lemma}{Lemmas}
\crefname{theorem}{Theorem}{Theorems}
\crefname{corollary}{Corollary}{Corollaries}
\crefname{proposition}{Proposition}{Propositions}
\crefname{definition}{Definition}{Definitions}
\crefname{remark}{Remark}{Remarks}

\newtheorem{theorem}{Theorem}[section]
\newtheorem{lemma}[theorem]{Lemma}
\newtheorem{corollary}[theorem]{Corollary}
\newtheorem{proposition}[theorem]{Proposition}
\theoremstyle{definition}
\newtheorem{definition}[theorem]{Definition}
\theoremstyle{remark}
\newtheorem{remark}[theorem]{Remark}
\numberwithin{equation}{section}

\let\originalleft\left
\let\originalright\right
\renewcommand{\left}{\mathopen{}\mathclose\bgroup\originalleft}
\renewcommand{\right}{\aftergroup\egroup\originalright}

\renewcommand{\le}{\leqslant}

\renewcommand{\ge}{\geqslant}
\allowdisplaybreaks
\makeatletter
\let\latexparagraph\paragraph
\RenewDocumentCommand{\paragraph}{som}{%
  \IfBooleanTF{#1}
    {\latexparagraph*{#3}}
    {\IfNoValueTF{#2}
       {\latexparagraph{\maybe@addperiod{#3}}}
       {\latexparagraph[#2]{\maybe@addperiod{#3}}}}%
}
\newcommand{\maybe@addperiod}[1]{#1\@addpunct{.}}
\makeatother

\let\epsilon \varepsilon
\newcommand{\eps}{\varepsilon}
\newcommand{\OPT}{\operatorname{OPT}}
\newcommand{\Lap}{\operatorname{Lap}}

\DeclareMathOperator*{\E}{\mathbb{E}}
\DeclareMathOperator*{\ProbOp}{\mathbb{P}}
\renewcommand{\Pr}{\ProbOp}
\newcommand{\R}{\mathbb R}

\newcommand{\ind}{\mathbf 1}
\newcommand{\cF}{\mathcal F}
\newcommand{\cM}{\mathcal M}
\newcommand{\cP}{\mathcal P}
\newcommand{\privdist}{d_{\mathrm{priv}}}

\title{The Hardness of Private Release via Witness Recovery}
\author{Chenglin Fan\footnotemark[1] \and Zongrui Zou\footnotemark[2]}

\footnotetext[1]{Seoul National University. Email: \texttt{fanchenglin@gmail.com}}
\footnotetext[2]{Nanjing University. Email: \texttt{zou.zongrui@smail.nju.edu.cn}}
\date{}
\begin{document}
\hypersetup{pageanchor=false}
\pagestyle{empty}
\maketitle
\thispagestyle{empty}
\begin{abstract}
We study the hardness of privately releasing graph structures under differential privacy, and establish exact additive-error scales for correlation clustering and densest induced subgraph. For correlation clustering on $n$-vertex complete unweighted signed graphs, we prove an $\Omega(n\log n/\eps)$ additive lower bound under $(\eps,\delta)$-DP for fixed $0<\eps\le1$ and $0\le\delta\le n^{-2}$. This matches the pure-DP exponential mechanism including the logarithmic factor and pins down the information-theoretic error at $\Theta(n\log n/\eps)$. For densest induced subgraph (and every fixed-rank hypergraph), we prove an $\Omega(\log n/\eps)$ additive lower bound for every fixed approximation factor under $(\eps,\delta)$-DP with polynomially small $\delta$, improving prior $\Omega(\sqrt{\log n/\eps})$ bounds. We match this bound with a polynomial-time pure $\eps$-DP algorithm for fixed-rank hypergraphs achieving error $O(\log n/\eps)$, settling the efficient error scale at $\Theta(\log n/\eps)$ and upgrading guarantees from approximate to pure privacy. Both lower bounds show that relaxing to approximate DP with polynomially small $\delta$ yields no asymptotic improvement over pure DP in either problem.

Our lower bounds follow from a unified \emph{witness-recovery} framework that couples a random input graph with a nearby comparison graph concealing a single marked witness, via a reversible label swap for clustering and single-vertex deletion for density. Any accurate solution on the original graph narrows the witness down to a short list of candidates, whereas on the comparison graph the witness is indistinguishable from many alternatives; group privacy directly turns this recovery gap into an additive-error lower bound. Our pure-DP density algorithm instantiates the shifting framework of Chandra, Dinitz, Fan, and Zou (SODA 2026) by proving that auxiliary vertex rewards form a low-sensitivity dominating set, combined with a private density threshold and exact maximum-closure optimization.
\end{abstract}

\clearpage
\microtypesetup{protrusion=false}
\tableofcontents
\microtypesetup{protrusion=true}
\clearpage
\pagestyle{plain}
\setcounter{page}{1}
\hypersetup{pageanchor=true}

\section{Introduction}
Graph-structured data serves as a backbone of modern data analysis, modeling relational systems across social networks, financial transactions, communication logs, and biological interaction maps. Because the edges of such graphs often encode highly sensitive relationships between individuals, directly publishing graph statistics or structural findings can compromise personal privacy. Against this backdrop, differential privacy (DP)~\cite{dwork2006calibrating,dwork2014algorithmic} has emerged as the gold standard for privacy-preserving graph analysis. We consider \emph{edge differential privacy}, where the vertex set $V=[n]=\{1,\ldots,n\}$ is public and individual relationships are protected through the notion of neighboring inputs: two graphs are neighboring if they differ in a single edge. Formally, for privacy parameters $\eps\ge0$ and $0\le\delta<1$, a randomized mechanism $\cM$ is $(\eps,\delta)$-differentially private if, for every neighboring pair $G,G'$ with $G'$ obtained from $G$ by adding or deleting one edge, and every measurable output event $A$,
\[
 \Pr[\cM(G)\in A]\le e^\eps\Pr[\cM(G')\in A]+\delta.
\]
The case $\delta=0$ is referred to as \emph{pure} differential privacy, while allowing $\delta>0$ yields \emph{approximate} differential privacy.

While differential privacy has achieved substantial success in privately estimating scalar graph statistics including optimal objective values and cut or distance queries~\cite{nissim2007smooth,blocki2012johnson,gupta2012iterative,arora2019differentially,eliavs2020differentially,DLRSSY22,liu2024optimal, zou2025almost,fan2026recursive, fan2026private}, subgraph counts~\cite{KRSY11,CZ13,kasiviswanathan2013analyzing,ZCPSX15,IMC21, chen2026differentially, pfisterer2026publishing}, and degree distributions or global edge density~\cite{kasiviswanathan2013analyzing,day2016publishing,BCSZ18, raskhodnikova2026local}, releasing a single numerical summary is often insufficient for downstream network analysis. For example, learning that a sensitive network contains a high-density community or admits a low-disagreement clustering does not tell an analyst \emph{which} vertices form that community or \emph{how} entities should be grouped. To support actionable inference, private graph optimization must instead release \emph{explicit combinatorial structures}, such as a vertex subset or a partition of the graph. This requirement is qualitatively more demanding than value estimation: whereas an optimal value is a low-sensitivity scalar that can often be released with tiny additive error, an explicit structure lives in an exponentially large discrete output space and directly exposes membership relationships between vertices~\cite{gupta2010differentially,bun2021differentially,FHS22,dalirrooyfard2023nearly,dinitz2025almost,CDFZ26}. In this paper, we investigate the fundamental additive-error barriers and matching algorithms for private structural release through two canonical graph optimization problems: \emph{densest induced subgraph} (including its extension to fixed-rank hypergraphs), which asks for a vertex set maximizing induced edges per vertex, and \emph{minimum-disagreement correlation clustering}, which asks for a vertex partition of a complete signed graph minimizing disagreements with the pairwise signs.

The distinction between releasing an optimum value and releasing a solution is usually essential~\cite{dalirrooyfard2023nearly, dinitz2025almost, CDFZ26}. For densest subgraph detection, the optimal density changes by at most $1/2$ under one edge edit, so the Laplace mechanism estimates it with $O(1/\eps)$ error. However, a vertex set attaining that density can reveal which vertices form a hidden community. Similarly, a signed graph may have disagreement optimum zero, yet an accurate clustering reveals information about its planted partition. The privacy cost of these outputs depends on the information forced by an accurate solution, beyond the sensitivity of its objective value.

As for privately releasing the densest subgraph, Farhadi, Hajiaghayi, and Shi~\cite{FHS22} prove a sublogarithmic additive lower bound, reaching $\Omega(\sqrt{\log n/\eps})$ for polynomially small failure probability. Dinitz et al.~\cite{dinitz2025almost} achieve $O(\log n/\eps)$ additive error with no multiplicative loss under approximate privacy when $\delta$ is polynomially small. Under pure privacy, known efficient algorithms obtain logarithmic additive error with factor two~\cite{DHLLSZ25}, or factor $1+\xi$ with additive $O(\log^4n/(\eps\xi^3))$ for $0<\xi<1$~\cite{DLRSSY22}. These bounds leave open whether the $O(\log n)$ loss is necessary, and whether this purely additive error can be obtained under $\epsilon$-differential privacy.

For correlation clustering, the standard pure-private exponential mechanism attains additive $O(n\log n/\eps)$ with unrestricted computation~\cite{mcsherry2007mechanism}. Recent polynomial-time approximate-private algorithms already achieve a constant approximation factor and $\widetilde O_\eps(n)$ additive error~\cite{EKKLLMPTXZ26}. The known $\Omega(n)$ lower bound in Cohen-Addad et al.~\cite{DBLP:conf/nips/Cohen-AddadFLMN22}, however, does not determine whether the logarithmic factor in the information-theoretic benchmark by exponential mechanism is necessary. Therefore, improved algorithms alone do not settle either problem's privacy cost, the missing step is a sharper lower-bound method for structural outputs.

Establishing sharper lower bounds for private structural graph release poses a common obstacle: the same vertex set, cut, or partition can be accurate on many different inputs while still revealing sensitive local information. Standard packing arguments typically seek nearby inputs whose accurate outputs identify the underlying input within a chosen family~\cite{hardt2010geometry,dwork2014algorithmic}. For structural outputs, however, utility alone rarely forces identification of the entire graph, and comparing whole inputs often charges for far more edge edits than are actually needed to hide a local disclosure. To illustrate this mismatch, consider a planted $k$-clique: its density is $\Theta(k)$, yet comparing it against the empty graph changes $q=\binom{k}{2}=\Theta(k^2)$ edges. At the target scale $k=\Theta(\log n/\eps)$, group privacy over $\Theta(k^2)$ edits drives the privacy factor $e^{q\eps}$ super-polynomial in $n$, causing the accumulated approximate-privacy slack to exceed one for fixed $\eps>0$ and inverse-polynomial $\delta$; as a result, whole-instance packing stalls at $k=O(\sqrt{\log n/\eps})$.

Fingerprinting techniques~\cite{ullman2013answering, bun2014fingerprinting, dwork2015robust} face a complementary limitation. Classical fingerprinting arguments show that statistical accuracy on linear or coordinate-wise queries forces a correlation that traces a contributing record~\cite{bun2014fingerprinting}, with extensions covering sparse selection~\cite{steinke2017tight}. Structural utility, by contrast, is usually an aggregate combinatorial objective, so extracting a tracing correlation requires nontrivial additional machinery: a near-optimal dense set may omit most vertices altogether, while small clustering cost can concentrate its disagreements on particular vertices without violating global accuracy. Moreover, translating record-level tracing to graphs often alters an entire vertex neighborhood at once, incurring far more edge edits than edge privacy permits. Taken together, the limitations of packing and fingerprinting naturally lead to the following question:
\begin{quote}
\textit{Can we directly translate structural utility into approximate-privacy lower bounds using only small, local edge modifications?}
\end{quote}
We answer this question in the affirmative by introducing a new, unified lower-bound framework for private structural graph release, the \emph{witness-recovery method}. Rather than comparing whole graphs against a blank reference, our framework couples a random input graph with a nearby comparison graph that conceals a single marked local \emph{witness} (such as a vertex's membership in a planted clique or its cluster label). An objective-specific list decoder then converts any accurate structural output into a short list of candidate witnesses: on the original graph, accurate release forces the true witness into the list with significant probability, whereas on the comparison graph, the concealed witness remains indistinguishable from many alternatives. Group privacy across this local coupling then leads to a contradiction. In the planted $k$-clique example, concealing one marked vertex requires only $k-1$ edge deletions instead of $\binom{k}{2}$, bypassing the $\sqrt{\log n/\eps}$ packing barrier and reaching the sharper $\Theta(\log n/\eps)$ scale under approximate edge privacy. Instantiating this framework yields tight approximate-private lower bounds for both densest induced subgraph (via single-vertex deletion) and correlation clustering (via reversible label swaps). On the upper bound side, we complement our density lower bound with a matching polynomial-time pure-private algorithm built on the shifting framework of Chandra, Dinitz, Fan, and Zou~\cite{CDFZ26}.

\subsection{Our Results}\label{sec:our-results}

In this paper, we introduce and formalize a new framework for proving information-theoretic lower bounds in differential privacy, which we call the \emph{witness-recovery method}. We present this abstract framework and its general privacy theorem in full detail in \cref{sec:witness}. As applications of this new technique, we resolve the additive error scales for the following two graph release problems, closing the logarithmic gaps in the literature.


\subsubsection{Application I: Densest subgraph}\label{sec:intro-dsg}
\paragraph{Problem definition.}
An input to densest induced subgraph (DSG) is a simple unweighted graph $G=(V,E)$. For $S\subseteq V$, put $e_G(S)=|\{e\in E:e\subseteq S\}|$. A feasible solution is a nonempty vertex set, with density and optimum
\[
 \rho_G(S)=\frac{e_G(S)}{|S|},\qquad
 \rho^*(G)=\max_{\varnothing\ne S\subseteq V}\rho_G(S).
\]
For $\alpha\ge1$ and $\beta\ge0$, a factor-$\alpha$, additive-$\beta$ solution satisfies $\rho_G(S)\ge\rho^*(G)/\alpha-\beta$. The hypergraph extension has input $H=(V,E)$ with $E\subseteq\binom Vd$, for $d\ge2$; define $e_H(S)=|\{e\in E:e\subseteq S\}|$, $\rho_H(S)=e_H(S)/|S|$, and $\rho^*(H)=\max_{S\ne\varnothing}\rho_H(S)$. Graphs are the case $d=2$. 

We give matching lower and upper bounds for private densest subgraph, including a polynomial-time pure-private algorithm with no multiplicative loss ($\alpha = 1$). 

\begin{theorem}[DSG lower bound; graph specialization of \cref{cor:density-asymptotic}]\label{thm:intro-density-lower}
Fix $\alpha\ge1$ and $0<\eps\le1$. For all sufficiently large $n$ and $0\le\delta\le n^{-2}$, an $(\eps,\delta)$-edge-private algorithm guaranteeing
\[
 \Pr[\rho_G(S)\ge\rho^*(G)/\alpha-\beta]\ge2/3
\]
on every $n$-vertex graph must have $\beta=\Omega_\alpha(\log n/\eps)$. The same lower bound holds if the guarantee is instead $\E\rho_G(S)\ge\rho^*(G)/\alpha-\beta$ on every input.
\end{theorem}
\Cref{cor:density-asymptotic} proves the stronger version for every fixed hyperedge rank, polynomially small $\delta$, and an explicit range of $\eps$ decreasing with $n$.

\paragraph{A matching algorithm for density.}
Note that the above DSG lower bound is tight for $\delta = o(1/n)$ due to the $O(\sqrt{\log n\log(1/\delta)}/\epsilon)$ upper bound in Dinitz et al.~\cite{dinitz2025almost}. In this paper, we further show that this $\Theta(\log n/\epsilon)$ bound can even be achieved with a \textit{pure} differentially private algorithm.

\begin{theorem}[Matching pure-private DSG algorithm; graph specialization of \cref{thm:density-upper}]\label{thm:intro-density-upper}
For every $\eps>0$ and $0<\eta<1$, there is a polynomial-time pure $\eps$-edge-private algorithm that returns a nonempty vertex set $S$ satisfying
\begin{equation}\label{eq:intro-density}
 \Pr\!\left[\rho_G(S)\ge\rho^*(G)-O\!\left(\frac{\log(n/\eta)}{\eps}\right)\right]\ge1-\eta.
\end{equation}
\end{theorem}

The algorithm in \cref{thm:intro-density-upper} applies the shifting framework of Chandra, Dinitz, Fan, and Zou~\cite{CDFZ26}. It satisfies pure privacy with no relative error, while the lower bound also applies to approximate-private algorithms allowed a fixed multiplicative loss. In \cref{sec:density-algorithm}, we also show that for hypergraph case with rank $d$, the upper error becomes $O(d\log(n/\eta)/\eps)$ and the same tightness conclusion holds.


\paragraph{Comparison with prior work.}
\Cref{tab:dsg-comparison} places our density bounds in the context of prior results on edge-private densest subgraph. On the lower-bound side, Nguyen and Vullikanti~\cite{NV21} and Farhadi, Hajiaghayi, and Shi~\cite{FHS22} both stop at $\Omega(\sqrt{\log n/\eps})$, an artifact of applying packing argument~\cite{hardt2010geometry,dwork2014algorithmic}. In contrast, \cref{thm:intro-density-lower} removes the square root on both $\log n$ and $1/\eps$, and holds for every fixed multiplicative factor $\alpha \ge 1$. On the upper-bound side, prior polynomial-time algorithms either incurred a multiplicative loss under pure privacy~\cite{FHS22,DLRSSY22,DHLLSZ25} or required approximate privacy to achieve factor one~\cite{dinitz2025almost}. In \Cref{thm:intro-density-upper} we remove the multiplicative loss under pure $\eps$-DP while retaining $O(\log n/\eps)$ additive error. Together, we settle the optimal error for private densest subgraph release at $\Theta(\log n/\eps)$ in the regime $\delta = n^{-\Theta(1)}$.

\begin{table}[h]
\centering\small
\begin{tabular}{@{}lccc@{}}
\toprule
Reference & Privacy & Mult.\ factor & Additive error \\
\midrule
\multicolumn{4}{@{}l}{\emph{Polynomial-time upper bounds (edge-DP)}} \\[2pt]
Nguyen--Vullikanti~\cite{NV21}
  & $(\eps,\delta)$-DP & $2$ & $O\!\left(\frac{\log n\log(1/\delta)}{\eps}\right)$ \\
Farhadi--Hajiaghayi--Shi~\cite{FHS22}
  & $\eps$-DP & $2$ & $O\!\left(\frac{\log^{2.5} n}{\eps}\right)$ \\
Dhulipala et al.~\cite{DLRSSY22}
  & $\eps$-DP & $1+\xi$ & $O\!\left(\frac{\log^4 n}{\eps\xi^3}\right)$ \\
Dinitz et al.~\cite{dinitz2025almost}
  & $(\eps,\delta)$-DP & $1$ & $O\!\left(\frac{\sqrt{\log n\log(n/\delta)}}{\eps}\right)$ \\
Dhulipala et al.~\cite{DHLLSZ25}
  & $\eps$-DP & $2$ & $O\!\left(\frac{\log n}{\eps}\right)$ \\
\textbf{This work (\cref{thm:intro-density-upper})}
  & $\boldsymbol{\eps}$\textbf{-DP} & $\mathbf{1}$ & $\boldsymbol{O\!\left(\frac{\log n}{\eps}\right)}$ \\
\midrule
\multicolumn{4}{@{}l}{\emph{Information-theoretic lower bounds (edge-DP)}} \\[2pt]
Nguyen--Vullikanti~\cite{NV21}
  & $(\eps,\delta)$-DP & $1$ & $\Omega\!\left(\sqrt{\frac{\log n}{\eps}}\right)$ \\
Farhadi--Hajiaghayi--Shi~\cite{FHS22}
  & $(\eps,\delta)$-DP & any fixed $\alpha\ge 1$ & $\Omega_\alpha\!\left(\sqrt{\frac{\log n}{\eps}}\right)$ \\
\textbf{This work (\cref{thm:intro-density-lower})}
  & $\boldsymbol{(\eps,\delta)}$\textbf{-DP} & \textbf{any fixed }$\boldsymbol{\alpha\ge 1}$ & $\boldsymbol{\Omega_\alpha\!\left(\frac{\log n}{\eps}\right)}$ \\
\bottomrule
\end{tabular}
\caption{Centralized edge-private densest subgraph bounds on $n$-vertex graphs (at a constant success probability) for fixed $0<\eps\le 1$. Note that, in the standard inverse-polynomial regime $\delta = n^{-\Theta(1)}$, the additive errors of~\cite{NV21} and~\cite{dinitz2025almost} are $O(\log^2 n/\eps)$ and $O(\log n/\eps)$, respectively.}
\label{tab:dsg-comparison}
\end{table}

\Needspace{13\baselineskip}
\subsubsection{Application II: Correlation clustering}\label{sec:intro-cc}
\paragraph{Problem definition.}
An input to minimum-disagreement correlation clustering (CC) is a complete unweighted signed graph $G=(V,E^+,E^-)$, where $E^+$ and $E^-$ partition $\binom V2$. Let $\cP_n$ be the set of all partitions of $V$, with no restriction on the number of blocks. For $P\in\cP_n$, write $u\sim_Pv$ if $u$ and $v$ lie in the same block. The cost and optimum are
\[
 F_G(P)=\sum_{uv\in E^+}\ind[u\not\sim_Pv]
       +\sum_{uv\in E^-}\ind[u\sim_Pv],\qquad
 \OPT(G)=\min_{P\in\cP_n}F_G(P).
\]
A factor-$\alpha$, additive-$\beta$ solution has $F_G(P)\le\alpha\OPT(G)+\beta$. Since an input $G=(V,E^+,E^-)$ is in one-to-one correspondence with a usual unweighted graph $G = (V,E)$, where $E^-$ corresponds to non-edges, edge-level privacy extends naturally: a neighboring graph flips the sign of one edge.

For private correlation clustering, we use our witness-recovery framework to show the following hardness result for approximate differential privacy:

\begin{theorem}[CC lower bound; \cref{cor:cc-asymptotic}]\label{thm:intro-cc}
For every fixed $0<\eps\le1$, all sufficiently large $n$, and $0\le\delta\le n^{-2}$, every $(\eps,\delta)$-edge-private clustering algorithm has a complete unweighted signed input $G$ with $\OPT(G)=0$ such that
\begin{equation}\label{eq:intro-cc}
 \E F_G(\cM(G))=\Omega\!\left(\frac{n\log n}{\eps}\right).
\end{equation}
Any guarantee $F_G(\cM(G))\le\alpha\OPT(G)+\beta$ with probability at least $2/3$ on every input likewise requires $\beta=\Omega(n\log n/\eps)$, regardless of $\alpha\ge1$.
\end{theorem}

The earlier $\Omega(n)$ lower bound of Cohen-Addad et al.~\cite{DBLP:conf/nips/Cohen-AddadFLMN22} holds for $\eps\le1$ and $\delta\le0.1$. In the regime $\delta\le n^{-2}$, \cref{thm:intro-cc} strengthens this to $\Omega(n\log n/\eps)$. We note that it is theoretically interesting to show this extra logarithmic factor, as applying the standard exponential mechanism~\cite{mcsherry2007mechanism} over all possible partitions is pure $\eps$-DP and gives exactly $\OPT+O(n\log n/\eps)$ (see \cref{cor:cc-benchmark} for details). Thus \cref{thm:intro-cc} shows that this information-theoretic upper bound given by the exponential mechanism is optimal even including a logarithmic factor. For efficient implementations, Eli\'a\v{s} et al.~\cite[Corollary~2]{EKKLLMPTXZ26} very recently give a polynomial-time $(\eps,n^{-10})$-private algorithm with high-probability cost $1.387\,\OPT+\widetilde O_\eps(n)$ for fixed $\eps>0$. Our lower bound applies in this privacy regime, and this efficient guarantee matches our lower bound up to polylogarithmic factors.
\section{Technical Overview}\label{sec:overview}
A common trad-off for proving lower bounds in differential privacy is to compare two inputs that are \emph{close} enough that privacy forces their output distributions to be similar, yet \emph{different} enough that no single output can be accurate for both. The classical {packing} approach~\cite{hardt2010geometry,dwork2014algorithmic} builds this trad-off at the level of entire inputs. It constructs a large family of graphs whose accurate outputs do not overlap, and compares every graph in the family against a single common reference graph, such as the empty graph. For structural graph release, however, this whole-graph strategy runs into two obstacles. First, a single vertex subset or partition is often accurate on many different graphs at once, so utility rarely identifies the entire input. Second, erasing an entire planted structure to reach a common reference requires editing too many edges. Because group privacy degrades exponentially with the number of edge edits, comparing distant graphs quickly loses its bite: under approximate privacy, once the edit distance grows past $O(\log(1/\delta)/\eps)$, the privacy bound becomes vacuous and yields no contradiction.

Our core idea to bypass whole-graph packing is to preserve the global planted structure and erase only a \emph{single} random witness, turning a global optimization guarantee into an asymmetric local recovery game. To see this mechanism in its cleanest form, we first strip away the density analysis in a simplified warm-up.


\subsection{Warm-up: hiding one vertex of a planted clique}
Consider pure privacy and a simplified recovery task. We first construct the input graph $G$ by planting a clique on a uniformly random $k$-set $B$ among $n$ vertices, and leaving all remaining vertices isolated. Suppose a mechanism always outputs a set of size exactly $k$ and, on every such input, captures at least half of $B$ with probability at least $2/3$. These simplifying assumptions let us focus on the privacy argument first, postponing the density calculation to the next subsection.

After sampling $B$, secretly mark a uniformly random vertex $v\in B$ without revealing $v$ to the mechanism. Whenever the mechanism succeeds, at least half of the $k$ vertices in $B$ appear in its output. Averaging over both the random instance and the mechanism's internal coins, the returned set contains $v$ with probability at least $1/3$. Here, we do not try to recover the entire clique.

Now form a comparison graph $\widehat{G}$ by deleting only the $k-1$ clique edges incident to $v$, leaving a $(k-1)$-clique on $C=B\setminus\{v\}$ and $n-k+1$ isolated vertices. Conditioned on this entire comparison graph (and even on $C$ itself), the marked vertex $v$ is uniformly distributed among the $n-k+1$ vertices outside $C$, since attaching any one of them to $C$ produces an equally likely original clique. Running the mechanism on this comparison graph with fresh coins therefore provides no information about which of these vertices is $v$, so its $k$-vertex output contains $v$ with probability at most $k/(n-k+1)$.

For every fixed realization of $B$ and $v$, containing $v$ or not is a fixed event in the output space. Suppose the mechanism is $\epsilon$-edge differentially private. Since $\widehat{G}$ is obtained from $G$ by deleting $k-1$ edges, applying group privacy (\cref{lem:group}) across this change and averaging gives
\begin{equation}\label{eq:overview-warmup}
 \frac13\le e^{(k-1)\eps}\frac{k}{n-k+1}.
\end{equation}
For fixed $\eps>0$ and $k$ chosen as a sufficiently small constant times $\log n/\eps$, the right-hand side vanishes as $n\to\infty$, yielding a contradiction. Thus no $\eps$-DP mechanism can reliably recover half of a planted $k$-clique (using a $k$-vertex output) unless $k=\Omega(\log n/\eps)$, which already matches the $\Omega(\log n/\eps)$ density scale. By preserving almost the entire clique and erasing only the witness $v$, the comparison cuts the edit cost from quadratic $\binom{k}{2}$ to linear $k-1$, matching the linear scale of the planted density.

\paragraph{What the warm-up leaves open.}
Turning this toy calculation into our full lower bounds requires resolving several obstacles that the warm-up set aside. First, a real densest-subgraph mechanism is not restricted to outputting $k$ vertices and only promises high density (possibly up to an arbitrary fixed multiplicative factor $\alpha$, or only in expectation); in particular, nothing prevents it from outputting all $n$ vertices on the comparison graph $\widehat{G}$ and trivially capturing $v$. Second, extending from pure to approximate $(\eps,\delta)$-DP requires keeping the accumulated additive privacy slack negligible alongside the multiplicative factor $e^{q\eps}$. Third, and most substantively for broader structural problems such as correlation clustering, the output is an \emph{unlabeled partition} rather than a vertex set, so there is no built-in candidate list; worse, naively erasing one vertex's incident edges fails completely because the resulting cluster-size imbalance immediately exposes the hidden label, and any comparison graph that alters the input distribution can break control over the decoder's list size. Overcoming these barriers requires our general list-decoding inequality together with problem-specific decoders and distribution-preserving local edits, which we develop next.
\subsection{From the warm-up to a general witness-recovery principle}
The warm-up relies on three modular ingredients: objective accuracy forces the output to capture the witness with constant probability; the comparison graph leaves the witness uniform among many candidates; and the comparison output produces only a short candidate list. None of these ingredients requires the witness to be a vertex or the mechanism's output to have a fixed size.

Abstracting this trade-off yields our general witness-recovery inequality (\cref{thm:witness}), a direct consequence of group privacy (\cref{lem:group}). Consider a coupled experiment that samples an input graph $G$, a hidden witness, and a nearby comparison graph $\widehat{G}$ (possibly with side information), together with a deterministic list decoder that maps the mechanism's output and the side information to a candidate list of witnesses. Suppose three bounds hold:
\begin{itemize}
 \item \emph{Local edits:} $G$ and $\widehat{G}$ differ in at most $q$ edge edits.
 \item \emph{Posterior indistinguishability:} conditioned on $\widehat{G}$ and the side information, every witness has probability at most $1/M$.
 \item \emph{Short comparison list:} applying the list decoder to $\mathcal{M}(\widehat{G})$ and the side information produces a candidate list of expected size at most $\ell$.
\end{itemize}
Because the mechanism runs on $\widehat{G}$ independently of the hidden witness, the comparison list captures the witness with probability at most $\ell/M$. Applying $(\eps,\delta)$-group privacy (\cref{lem:group}) across the $q$ edits then yields
\begin{equation}\label{eq:overview-witness}
 \Pr[\text{recover the witness on } G]
 \le e^{q\eps}\frac{\ell}{M}
       +\delta\sum_{j=0}^{q-1}e^{j\eps}.
\end{equation}

To turn \eqref{eq:overview-witness} into a sharp lower bound, the construction must align two competing demands: hiding the witness cheaply ($q$ small) while keeping it genuinely ambiguous in the comparison graph ($M$ large), and defining a list decoder that preserves high recovery on accurate outputs without ever producing a long list on the comparison graph ($\ell$ small).

\paragraph{Density itself bounds the list size.}
In the actual densest-subgraph problem, a mechanism may return any nonempty vertex set $S$, and could trivially include the mark $v$ by outputting all $n$ vertices. Density alone closes this loophole. On a planted $k$-clique $B$ (with all other vertices isolated), a subset $S$ containing $t$ clique vertices has at most $\binom{t}{2}$ induced edges and density $\binom{t}{2}/|S|$. To obtain density at least $(k-1)/(4\alpha)$ for a fixed approximation factor $\alpha$, it forces that
\[
 |S|\le2\alpha k,
 \qquad |S\cap B|\ge k/(2\alpha),
\]
because including too many isolated vertices dilutes the average degree while capturing too few clique vertices starves the numerator. Every sufficiently dense output is thus automatically a short list that hits a uniform mark $v\in B$ with constant probability (\cref{lem:density-decoder}). Defining the decoder to discard any output larger than $2\alpha k$ preserves all accurate runs while capping the list size at $\ell\le 2\alpha k$ on every execution on the comparison graph, even if the mechanism fails there.

\paragraph{Local edits also control approximate privacy.}
Substituting $q=k-1$, $M=n-k+1$, and $\ell\le2\alpha k$ into \eqref{eq:overview-witness} for fixed $0<\eps\le1$ and $k=c\log n/\eps$ (for a small constant $c>0$) makes the first term $O_\alpha(k n^{c-1})$ and, for $\delta\le n^{-2}$, bounds the second term by $\delta k n^c$; both terms vanish. By contrast, any mechanism with additive error sufficiently smaller than $k/\alpha$ forces a constant recovery probability on the left, yielding an $\Omega(\log n/\eps)$ lower bound for every fixed multiplicative factor $\alpha$. Expected-density guarantees lead to the same contradiction: because density never exceeds $(k-1)/2$ on these instances, high expected density implies a constant probability of clearing the decoding threshold by Markov inequality.


\subsection{Clustering: anchoring unlabeled partitions and balanced swaps}
Correlation clustering poses a different challenge for the witness-recovery framework. In densest subgraph, an output subset $S$ directly lists vertices, so a simple size cutoff already serves as a list decoder. A clustering output, by contrast, is an \emph{unlabeled partition}: it groups vertices into blocks without naming which planted cluster each block represents, and it may split planted clusters, merge several together, or use an arbitrary number of blocks. To instantiate witness recovery here, we must both make a vertex's cluster label readable from an unlabeled partition and design a local edit that conceals that label without breaking control over the comparison list.

\paragraph{Public anchors make labels readable.}
Fix $n=2bs$ vertices and split them publicly into two halves: $b$ known \emph{anchor} groups of size $s$ each (labeled $1,\dots,b$), and a pool of $bs$ \emph{candidate} vertices. To generate the input graph $G$, assign the $bs$ candidates uniformly at random to the $b$ labels with exactly $s$ candidates per label, forming $b$ balanced planted clusters of size $2s$ (each combining one anchor group with the candidates assigned its label). All within-cluster pairs receive $+$ signs and all cross-cluster pairs receive $-$ signs, so the planted partition has optimum disagreement cost zero. Our hidden witness is the true label of a uniformly random candidate vertex $u$.

Given any output partition, the decoder reads candidate $u$'s label by inspecting the block containing $u$ and listing every label whose anchor group holds a majority (more than $s/2$ vertices) in that block. This majority rule works regardless of how blocks are split or merged, and every decoding mistake is paid for by local disagreements (\cref{lem:cc-charging}): omitting $u$'s true label forces at least $s/2$ positive pairs between $u$ and its own anchors to be separated, while listing each false label forces more than $s/2$ negative pairs between $u$ and that label's anchors to be co-clustered. Crucially, all of these candidate--anchor pairs are disjoint across candidates and labels. Thus, if a mechanism achieves expected disagreement cost at most $c\cdot bs^2$ for a sufficiently small constant $c>0$, then a uniformly random candidate $u$ accounts for at most $c\cdot s$ such disagreements on average, guaranteeing constant recovery probability and expected list size $O(1)$ on $G$.

\paragraph{Why erasing a vertex fails, and how a swap hides it.}
To conceal the label of a selected candidate $u$, we cannot simply flip all of $u$'s incident edges to $-$, as doing so would leave $u$'s true anchor group with only $s-1$ associated candidates and immediately reveal the hidden label from the imbalance. Instead, we exchange $u$'s label with that of a uniformly random candidate $w$ from a different cluster. This swap preserves all cluster sizes and flips only $q=8s-4$ edge signs: each of $u$ and $w$ reverses its signs to the $4s-2$ vertices in their two clusters, while the pair $\{u,w\}$ remains negative.

Crucially, this exchange is reversible (\cref{lem:swap}). Performing the same swap in reverse yields an equally likely experiment, so conditioned on the comparison graph and the selected candidate $u$, its original label is uniform over the $b-1$ other labels ($M=b-1$). Moreover, the comparison graph itself follows the exact same uniform balanced distribution independently of $u$, so the mechanism's expected disagreement cost on the comparison graph still bounds the expected comparison-list size by $\ell=O(1)$.

\paragraph{Scaling from one witness to linear error.}
Plugging $q=8s-4$, $M=b-1$, and $\ell=O(1)$ into \eqref{eq:overview-witness} and choosing $s$ as a small constant times $\log b/\eps$ drives the right-hand side to zero for $\delta\le n^{-2}$ and fixed $\eps$. Avoiding a contradiction therefore requires $\Omega(bs^2)=\Omega(n\log n/\eps)$ expected disagreements, even on optimum-zero instances. Intuitively, the extra factor of $n$ arises because each of the $bs=\Theta(n)$ candidates requires $\Omega(s)$ disagreements to hide its label, so a sublinear-per-vertex error budget leaves a random candidate decodable.

\subsection{The matching density upper bound: shifting noise from edges to vertices}
Matching our $\Omega(\log n/\eps)$ lower bound under pure edge privacy requires moving beyond generic private optimization tools. Although a single edge edit changes any fixed set's density by at most $1/2$, the standard exponential mechanism must pay for the $2^n-1$ possible nonempty subsets, incurring $O(n/\eps)$ additive error while also running in exponential time (\cref{lem:exponential-utility}). Directly adding noise to all $\binom{n}{2}$ edge slots fares poorly as well: inside a candidate subset $S$, independent edge perturbations accumulate across $\binom{|S|}{2}$ pairs and overwhelm the density ratio even after dividing by $|S|$. Interestingly, we show that edge privacy can be achieved by injecting independent noise at the $n$ \emph{vertices} instead of edges. By expressing density through a threshold, we turn edge edits into small local adjustments on auxiliary vertex rewards and apply the shifting framework of Chandra, Dinitz, Fan, and Zou~\cite{CDFZ26}. Because there are only $n$ vertex perturbations, their maximum magnitude is $O(\log n/\eps)$, which translates directly into an $O(\log n/\eps)$ additive density guarantee computable in polynomial time.

\paragraph{The shifting framework: absorbing input edits into noise.}
The shifting framework~\cite{CDFZ26} (\cref{thm:shifting}) offers a black-box recipe for proving pure differential privacy when a mechanism outputs the \emph{exact} maximizer of an objective. Rather than adding noise to every sensitive input coordinate (such as all $\binom{n}{2}$ edge slots), the shifting mechanism works by first identifying a much smaller set of perturbable variables, called a \emph{dominating set}, that can compensate for any single input edit. Specifically, consider an optimization objective over candidate outputs $S$ that depends on both the private input $G$ and an additional set of variables indexed by $D$. We say that $D$ is a \emph{dominating set} with shift cost $L$ if, for every neighboring pair $(G,G')$ and every candidate output $S$, there exists a deterministic shift $\Delta$ on the coordinates in $D$ (depending only on $G$, $G'$, and $S$) with $\|\Delta\|_1\le L$ such that applying the input edit together with $\Delta$ preserves $S$'s advantage over every competing solution: that is, the score of $S$ increases by at least as much as that of any other solution $S'$. Once such a dominating set $D$ is established, \cref{thm:shifting} supplies pure $\eps_0$-DP directly: simply add independent Laplace noise of scale $L/\eps_0$ \emph{only} to the variables in $D$, and return the exact maximizer under a fixed, data-independent tie-breaking order.


\paragraph{Replace the ratio by a linear surplus.}
For a fixed threshold $\lambda$, a vertex set $S$ has density exceeding $\lambda$ if and only if its linear surplus $e_G(S)-\lambda|S|$ is positive. Instead of directly optimizing $e_G(S)/ |S|$, we introduce auxiliary vertex rewards $z_v$, and consider the perturbed objective
\[
 Q(S)=e_G(S)-\lambda|S|+\sum_{v\in S}z_v,
 \qquad S\subseteq V,
\]
where $Q(\varnothing)=0$. 

The key structural property is that the effect of any single edge modification to the optimal $S$ can be completely \emph{offset} by adjusting the vertex rewards $z$ at its endpoints. Fix a maximizer $S$ of $Q$ under a fixed public tie-breaking order. If an edge is inserted with at least one endpoint outside $S$, decreasing the reward of one outside endpoint by $1$ leaves $Q(S)$ unchanged while penalizing every competing set that gains the new edge by the same amount, so no competitor can overtake $S$. Conversely, if an edge inside $S$ is deleted, increasing \emph{both} endpoint rewards by $1$ gives $S$ a net change of $-1+2=+1$, whereas any competing set gains at most $+1$ (whether it contains zero, one, or both endpoints; rewarding only one endpoint would allow a set containing just that endpoint to overtake $S$). The remaining edge edits require no adjustment.

These local corrections depend solely on the selected set $S$ and the edge edit, and change $\|z\|_1$ by at most $2$ (or at most $d$ in rank-$d$ hypergraphs). This establishes the dominating-set condition (\cref{lem:dominating}) required by the shifting theorem (\cref{thm:shifting}), immediately yielding pure privacy for the exact maximizer when each vertex receives independent Laplace noise of scale $d/\eps_0$.

\paragraph{Dividing by $|T|$ averages out the vertex noise.}
To ensure that optimizing $Q(S)$ is close to optimize $e_G(S)/|S|$, we split the privacy budget $\eps$ in half: we first estimate the optimal density $r$ privately using its low edge sensitivity (\cref{lem:density-sensitivity,lem:laplace-priv}) and shift the estimate downward to set $\lambda$, and then run the shifting selector at threshold $\lambda$ (\cref{lem:composition}). By Laplace tail (\cref{lem:laplace-tail}) and union bounds, we can set $B=O(\log(n/\eta)/\eps)$ so that with probability at least $1-\eta$, every vertex reward satisfies $|z_v|\le B$ and the threshold satisfies $r-4B\le\lambda\le r-2B$. Under this event, a truly densest set achieves strictly positive perturbed surplus (at least $B$ per vertex), forcing the selected maximizer $T$ to be nonempty with $Q(T)>0$, and hence the density of $T$ on $G$, $\rho_G(T)$, satisfies that:
\[
 \rho_G(T)>
 \lambda-\frac{1}{|T|}\sum_{v\in T}z_v
 \ge\lambda-B\ge r-5B.
\]
Crucially, dividing by $|T|$ converts the sum of vertex noises inside $T$ into an \emph{average}, which is bounded by the single worst vertex perturbation $B=O(\log(n/\eta)/\eps)$ with no multiplicative loss. The rank-$d$ extension gives $O(d\log(n/\eta)/\eps)$ (\cref{thm:density-upper}).

\paragraph{Exact selection via maximum-weight closure.}
Finally, the shifting privacy proof requires finding the \emph{exact} maximizer of $Q$ under a data-independent tie-breaking rule. We reduce this optimization to a minimum $s$–$t$ cut via Picard's maximum-weight closure construction~\cite{Picard76}: create a node of weight $+1$ for each edge and a node of weight $z_v-\lambda$ for each vertex, with directed arcs from each edge node to its endpoints encoding the constraint that collecting an edge's profit requires selecting all of its endpoints. A maximum-weight closed set corresponds directly to a maximizer of $Q$, and $n+1$ minimum-cut queries on a network of $n+|E|$ nodes recover the lexicographically first exact maximizer (\cref{prop:closure}).


\section{Preliminaries}\label{sec:prelim}
Throughout this paper, for a positive integer $m$, write $[m]=\{1,\ldots,m\}$; for a finite set $A$, write $2^A$ for its power set and $\binom Ad$ for its $d$-element subsets. Put $x_+=\max\{x,0\}$, and let $\ind[\mathcal E]$ denote the indicator of an event $\mathcal E$. For $x\in\R^m$, write $\|x\|_1=\sum_i|x_i|$, and let $\mathbf e_i$ be the $i$th coordinate vector. The vertex set $V=[n]$ and all algorithmic parameters are public. The graph objectives and feasible outputs are defined in \cref{sec:intro-dsg,sec:intro-cc}. Probabilities and expectations include all specified randomness; algorithmic coins are fresh and independent of the experiment generating the input.

\subsection{Basics of differential privacy}\label{sec:dp-basics}
\begin{definition}[edge-level neighboring and private distance]\label{def:adjacency}
Write $D\sim D'$ for the following symmetric neighboring relations, with the vertex set and, for hypergraphs, the rank fixed:
\begin{enumerate}[label=(\roman*),nosep]
\item Ordinary graphs, or $d$-uniform hypergraphs, are neighbors if their edge sets have symmetric difference of size one.
\item Complete signed graphs are neighbors if exactly one unordered pair has different signs.
\item For the auxiliary real-vector domain, $x,x'\in\R^m$ are neighbors if $x'-x=t\mathbf e_i$ for some $i\in[m]$ and $0<|t|\le1$.
\end{enumerate}
For a domain $\mathcal D$ with a fixed neighboring relation, $\privdist(D,D')$ is the length of a shortest neighboring path in $\mathcal D$, or $+\infty$ if none exists. Privacy is required on the full input domain, including intermediate inputs outside the planted families used in lower bounds.
\end{definition}

\begin{definition}[Differential privacy~\cite{dwork2006calibrating,dwork2014algorithmic}]\label{def:dp}
Let $\eps\ge0$ and $0\le\delta<1$. A randomized mechanism $\cM:\mathcal D\to\mathcal O$ is $(\eps,\delta)$-differentially private if, for every $D\sim D'$ and every measurable $A\subseteq\mathcal O$,
\[
 \Pr[\cM(D)\in A]\le e^\eps\Pr[\cM(D')\in A]+\delta.
\]
Pure $\eps$-DP means $\delta=0$. The terms edge-DP and hyperedge-DP specify the corresponding relation in \cref{def:adjacency}.
\end{definition}

\begin{lemma}[Post-processing~{\cite[Proposition~2.1]{dwork2014algorithmic}}]\label{lem:postprocess}
If $\cM:\mathcal D\to\mathcal O$ is $(\eps,\delta)$-DP and $K:\mathcal O\to\mathcal O'$ is a randomized mapping with no access to the input, then $K\circ\cM$ is $(\eps,\delta)$-DP. The random coins of $K$ are independent of the input and of the coins used by $\cM$.
\end{lemma}

\begin{lemma}[Adaptive sequential composition~{\cite[Theorem~B.1]{dwork2014algorithmic}}]\label{lem:composition}
Let $\cM_1,\ldots,\cM_k$ be mechanisms such that, for every $i$ and every fixed transcript $y_{<i}=(y_1,\ldots,y_{i-1})$, the map $D\mapsto\cM_i(D,y_{<i})$ is $(\eps_i,\delta_i)$-DP on $\mathcal D$. If $\sum_i\delta_i<1$, the transcript generated by $Y_i=\cM_i(D,Y_{<i})$ is $(\sum_i\eps_i,\sum_i\delta_i)$-DP.
\end{lemma}

\begin{lemma}[Group privacy~\cite{dwork2014algorithmic}]\label{lem:group}
If $\cM$ is $(\eps,\delta)$-DP and $\privdist(D,D')\le q$ for an integer $q\ge1$, then, for every measurable output event $A$,
\[
 \Pr[\cM(D)\in A]\le e^{q\eps}\Pr[\cM(D')\in A]+\delta H_q(\eps),
 \qquad H_q(\eps)=\sum_{j=0}^{q-1}e^{j\eps}.
\]
\end{lemma}
\begin{proof}
Along a path of length $\ell\le q$, substitute the inequality in \cref{def:dp} successively. Induction gives a multiplicative factor $e^{\ell\eps}$ and additive term $\delta\sum_{j=0}^{\ell-1}e^{j\eps}$. Both are bounded by their counterparts with $q$.
\end{proof}

\begin{definition}[Query and score sensitivity]\label{def:sensitivity}
For a query $f:\mathcal D\to\R^k$, its $\ell_1$-sensitivity is
\[
 \Delta_1(f)=\sup_{D\sim D'}\|f(D)-f(D')\|_1.
\]
For a score $u:\mathcal D\times\mathcal Y\to\R$ on a fixed nonempty finite output set $\mathcal Y$, its sensitivity is
\[
 \Delta_{\mathrm{sc}}(u)=\sup_{D\sim D'}\max_{y\in\mathcal Y}|u(D,y)-u(D',y)|.
\]
For a scalar query, sensitivity means $\Delta_1(f)$.
\end{definition}

\begin{definition}[Laplace distribution]\label{def:laplace}
For $b>0$, $\Lap(b)$ has density $p_b(t)=(2b)^{-1}\exp(-|t|/b)$ on $\R$.
\end{definition}

\begin{lemma}[Laplace mechanism~\cite{dwork2006calibrating}]\label{lem:laplace-priv}
Let $\eps>0$ and $\Delta>0$. If $f:\mathcal D\to\R^k$ has $\Delta_1(f)\le\Delta$, then $f(D)+(Z_1,\ldots,Z_k)$ is pure $\eps$-DP for independent $Z_i\sim\Lap(\Delta/\eps)$.
\end{lemma}

\begin{lemma}[Exponential mechanism: privacy~\cite{mcsherry2007mechanism}]\label{lem:exponential-privacy}
Let $\eps>0$, let $\mathcal Y$ be a fixed nonempty finite set, and let $u:\mathcal D\times\mathcal Y\to\R$ have score sensitivity at most $\Delta>0$. The mechanism $\cM_{\mathrm{exp}}$ defined by
\[
 \Pr[\cM_{\mathrm{exp}}(D)=y]
 =\frac{\exp(\eps u(D,y)/(2\Delta))}
 {\sum_{z\in\mathcal Y}\exp(\eps u(D,z)/(2\Delta))}
\]
is pure $\eps$-DP.
\end{lemma}

\begin{lemma}[Exponential mechanism: utility~\cite{mcsherry2007mechanism}; \cite{dwork2014algorithmic}, Corollary~3.12]\label{lem:exponential-utility}
Under the hypotheses of \cref{lem:exponential-privacy}, put $u^*(D)=\max_{y\in\mathcal Y}u(D,y)$. For every fixed input $D$ and every $t\ge0$,
\[
 \Pr\!\left[u^*(D)-u(D,\cM_{\mathrm{exp}}(D))
 >\frac{2\Delta}{\eps}(\log|\mathcal Y|+t)\right]\le e^{-t}.
\]
\end{lemma}

\begin{corollary}[Pure-private CC benchmark]\label{cor:cc-benchmark}
For $n\ge2$ and $\eps>0$, a pure $\eps$-edge-DP mechanism outputs a partition $P\in\cP_n$ satisfying, for every complete unweighted signed graph $G$ and every $0<\eta<1$,
\begin{gather*}
 \Pr\!\left[F_G(P)>\OPT(G)+\frac2\eps
       \left(n\log n+\log\frac1\eta\right)\right]\le\eta
\end{gather*}
\end{corollary}
\begin{proof}
Run the exponential mechanism over the finite output space $\cP_n$ with score function $u(G,P)=-F_G(P)$ and privacy parameter $\eps$. Note that the optimal score is
\[
 \max_{P'\in\cP_n} u(G,P') = -\min_{P'\in\cP_n} F_G(P') = -\OPT(G).
\]
Let $G$ and $G'$ be any two signed graphs, differing only in the sign of a single unordered pair $\{x,y\}$. For any fixed partition $P\in\cP_n$, flipping the sign of  $\{x,y\}$ changes its disagreement indicator between $0$ and $1$, regardless of whether $x$ and $y$ lie in the same block or in different blocks of $P$. Consequently,
\[
 |u(G,P)-u(G',P)| = |F_G(P)-F_{G'}(P)| = 1
\]
for every $P\in\cP_n$, so $u$ has global sensitivity $\Delta=1$. By \cref{lem:exponential-privacy}, the mechanism satisfies pure $\eps$-edge differential privacy.

It is easy to verify that $|\cP_n|\le |[n]^n|=n^n$ and therefore $\log|\cP_n|\le n\log n$. Therefore, apply \cref{lem:exponential-utility} with $t=\log(1/\eta)$ and $\Delta = 1$ directly completes the proof.
\end{proof}

\subsection{Probability tools}\label{sec:probability-tools}
\begin{lemma}[Laplace tails~\cite{dwork2014algorithmic}]\label{lem:laplace-tail}
If $X\sim\Lap(b)$, then $\Pr[|X|>t]=e^{-t/b}$ for $t\ge0$. If $X_1,\ldots,X_m$ each have distribution $\Lap(b)$, then for $0<\eta<1$,
\[
 \Pr\!\left[\max_{i\in[m]}|X_i|>b\log(m/\eta)\right]\le\eta.
\]
\end{lemma}

\begin{definition}[Two-sided geometric distribution]\label{def:geometric}
For $0<\theta<1$, let $\operatorname{Geo}_{\pm}(\theta)$ have mass function
\[
 p_\theta(t)=\frac{1-\theta}{1+\theta}\theta^{|t|},\qquad t\in\mathbb Z.
\]
\end{definition}

\begin{lemma}[Geometric likelihood ratios and tails]\label{lem:geometric-tools}
For $X\sim\operatorname{Geo}_{\pm}(\theta)$, integers $t,h$, and $r\in\mathbb Z_{\ge0}$,
\begin{equation}\label{eq:geo-ratio}
 p_\theta(t)\le\theta^{-|h|}p_\theta(t+h),\qquad
 \Pr[|X|>r]=\frac{2\theta^{r+1}}{1+\theta}\le2\theta^r.
\end{equation}
Consequently, for an integer-valued query $f$ of sensitivity at most one, $f(D)+X$ is pure $\log(1/\theta)$-DP.
\end{lemma}
\begin{proof}
The ratio bound follows from $|t+h|-|t|\le|h|$. Summing the two geometric series outside $[-r,r]$ gives the tail identity. For neighboring inputs, put $h=f(D)-f(D')\in\{-1,0,1\}$ and apply the ratio bound to each possible output. Summing over output events proves privacy by \cref{def:dp}.
\end{proof}

\section{The witness-recovery method}\label{sec:witness}
We now introduce our witness-recovery method for characterizing the hardness of privately outputting a graph structure. Our framwork formalizes an information-theoretic game of hide-and-seek between the input distribution and the private mechanism. Rather than relying on macroscopic graph identification (as is typical in packing arguments), we focus on the algorithm's propensity to inadvertently reveal a microscopic planted secret. We achieve this by constructing a probabilistic coupling between an original graph and a comparison graph. The original graph embeds a specific, localized feature, i.e., the ``witness'', while the comparison graph erases it using a minimal number of targeted edge edits.

To illustrate, consider a witness defined as a specific vertex within a planted dense subgraph. In the comparison graph, deleting a small number of incident edges strips away its structural distinctiveness, hiding the vertex by rendering it symmetrically equivalent to the rest of the graph. More generally, achieving structural utility on the original graph inevitably forces the mechanism to ``seek out'' and recover the witness, whereas the localized erasure in the comparison graph guarantees that the distinctiveness of the witness is removed, so that such recovery is also statistically impossible in the original graph under differential privacy constraints.


\subsection{Formalizing the graph coupling and decoder}

To formally define this mechanism, we characterize an underlying random experiment through a joint probability distribution over a four-tuple. Let $\cM : \mathcal{G} \to \mathcal{O}$ be a randomized algorithm satisfying $(\eps, \delta)$-differential privacy. To establish a lower bound, we define a joint probability distribution over a tuple $(G, W, \widehat{G}, Z)$:
\begin{itemize}
    \item $G \in \mathcal{G}$: The \emph{original input graph}. This is the graph on which the algorithm's utility is evaluated.
    \item $W \in \mathcal{W}$: The \emph{witness}, taking values in a finite universe $\mathcal{W}$. This represents a microscopic local secret planted within $G$ (e.g., the identity of a randomly marked vertex in a planted clique, or a specific cluster label).
    \item $\widehat{G} \in \mathcal{G}$: The \emph{comparison input graph}. This graph is constructed jointly with $G$ by applying a minimal number of targeted edge edits to \textit{conceal} the identity of $W$.
    \item $Z$: The \emph{auxiliary information}. This encapsulates any public contextual variables generated alongside the graphs. It is exclusively available to the analytical decoder for the lower-bound proof and is \emph{not} provided to the algorithm $\cM$.
\end{itemize}

Importantly, the mechanism $\cM$ receives only the graph (either $G$ or $\widehat{G}$) and computes its structural output using its own random coins, possessing no prior knowledge of $W$ or $Z$. We then define a deterministic \emph{decoder} function $L: \mathcal{O} \times \mathcal{Z} \to 2^{\mathcal{W}}$. The decoder takes the algorithm's output $o \in \mathcal{O}$ and the public auxiliary context $Z$, and returns a candidate list $L(o, Z) \subseteq \mathcal{W}$ of possible values for the witness. Note that, the generation of the tuple $(G, W, \widehat{G}, Z)$ is independent of the randomness of $\mathcal{M}$.

To characterize the privacy leakage, the coupling between $G$ and $\widehat{G}$, together with the auxiliary information must satisfy two extra premises. The first premise limits the privacy cost of the coupling:
\begin{enumerate}[label=(\roman*)]
      \item \textbf{Bounded Edit Distance}: There exists an integer $q \ge 1$ such that with probability $1$ over the joint distribution, the edit distance between the original and comparison graphs satisfies
\[
 \privdist(G,\widehat{G})\le q.
\]
That is, $G$ and $\widehat{G}$ differs by at most $q$ edges. \label{item:bounded_distance}
\item \textbf{Posterior Uncertainty}: There exists a constant $M \ge 1$ such that, with probability $1$ over the joint distribution, the conditional probability of recovering the true witness satisfies
\[
 \Pr[W=w\mid \widehat{G},Z]\le 1/M \qquad\text{for every }w\in\mathcal W.
\]
That is, once the graph is modified into $\widehat{G}$, the true identity of the witness becomes uncertain upon full observation of $(\widehat{G}, Z)$ (i.e., even if an adversary knows the entire graph structure and the auxiliary context). \label{item:uncertainty}
\end{enumerate}

\subsection{The witness-recovery principle}

With the random experiment formalized, we now prove the main theorem. The theorem isolates the trafe-off between the structural utility on the original graph $G$ and the Bayesian impossibility of guessing the witness on the comparison graph $\widehat{G}$.

\begin{theorem}[Witness-recovery lower-bound principle]\label{thm:witness}
Suppose a graph coupling $(G,W,\widehat{G},Z)$ (where $W\in \mathcal{W}, Z\in \mathcal{Z}$) satisfying the bounded edit distance constraint~\ref{item:bounded_distance} for an integer $q \ge 1$, and the posterior uncertainty constraint~\ref{item:uncertainty} for some real $M \ge 1$. If a randomized mechanism $\cM : \mathcal{G}\rightarrow \mathcal{O}$ is $(\eps,\delta)$-differentially private, then for any $L: \mathcal{O}\times \mathcal{Z}\rightarrow 2^{\mathcal{W}}$,
\begin{equation}\label{eq:witness}
 \Pr[W\in L(\cM(G),Z)]
 \le \frac{e^{q\eps}}{M}\E|L(\cM(\widehat{G}),Z)|+\delta \sum_{j=0}^{q-1}e^{j\eps},
\end{equation}
where the probability and expectation are taken over both the joint distribution of $(G,W,\widehat{G},Z)$ and the internal coins of $\cM$.
\end{theorem}
\begin{remark}
  According to \cref{thm:witness}, any utility guarantee that forces the original recovery probability to be at least $p_* > 0$ while simultaneously bounding the expected comparison list size $\E|L(\cM(\widehat{G}),Z)|$ by $\ell$ is impossible whenever $p_* > e^{q\eps}\frac{\ell}{M}+\delta \sum_{j=0}^{q-1}e^{j\eps}.$ 
  Intuitively, the comparison list size $\ell$ bounds the number of guesses the decoder makes when the witness is hidden: in $\widehat{G}$, as the witness is obscured among $M$ possibilities (according to~\ref{item:uncertainty}), making at most $\ell$ guesses in expectation succeeds only with probability at most $\ell/M$. When $\ell \ll M$, differential privacy prevents this negligible chance from jumping to a non-trivial probability $p_*$ on the original graph unless the edit distance $q$ is sufficiently large.
\end{remark}
\begin{proof}
(Of \cref{thm:witness}.) We first freeze the external randomness and fix a specific realization $(g, w, \widehat{g}, z)$ drawn from the joint distribution of $(G, W, \widehat{G}, Z)$. We define the output event $A_{w,z} \subseteq \mathcal{O}$ as the set of all outputs that cause the decoder's list to successfully include the true witness $w$:
\[
 A_{w,z} = \{o \in \mathcal{O} : w \in L(o, Z=z)\}.
\]
As the randomness of $\cM$ is independent of the graph generation, the event $A_{w,z}$ depends solely on the execution of $\cM$. Since $\privdist(g, \widehat{g}) \le q$, applying the standard group privacy inequality (\cref{lem:group}) over the internal coins of $\cM$ yields:
\[
 \Pr_{\cM}[\cM(g)\in A_{w,z}]
 \le e^{q\eps}\Pr_{\cM}[\cM(\widehat{g})\in A_{w,z}]+\delta H_q(\eps).
\]
Here $H_q(\eps) = \sum_{j=0}^{q-1}e^{j\eps}$. Taking the expectation of both sides over the joint distribution $(G, W, \widehat{G}, Z)$, by the law of total probability, 
\begin{equation}\label{eq:proof-unconditional}
 \Pr[W\in L(\cM(G),Z)] \le e^{q\eps}\Pr[W\in L(\cM(\widehat{G}),Z)]+\delta H_q(\eps).
\end{equation}
We then bound the probability $\Pr[W\in L(\cM(\widehat{G}),Z)]$ that the algorithm accidentally recovers the witness when executed on the comparison graph $\widehat{G}$. To do this, we condition on the variables $(\widehat{G}, Z)$ and the specific output $o \sim \cM(\widehat{G})$. Because $\cM$ operates on $\widehat{G}$ using independent random coins, its output $o$ contains zero additional information about the true witness $W$ beyond what is already present in $(\widehat{G}, Z)$. Thus, the conditional distribution of $W$ remains unchanged by the observation of $o = \mathcal{M}(\widehat{G})$:
\[
 \Pr[W = w \mid \widehat{G}, Z, o] = \Pr[W = w \mid \widehat{G}, Z].
\]
Using the law of total probability and the posterior uncertainty premise~\ref{item:uncertainty}, the conditional probability of a successful recovery is bounded by:
\begin{align*}
 \Pr[W\in L(o,Z)\mid \widehat{G},Z,o]
 &= \sum_{w\in L(o,Z)}\Pr[W=w\mid \widehat{G},Z] \\
 &\le \sum_{w\in L(o,Z)} \frac{1}{M} = \frac{|L(o,Z)|}{M}.
\end{align*}
Taking the unconditional expectation of this upper bound over the entire experiment (removing the conditioning on $\widehat{G}, Z, o$) yields:
\[
 \Pr[W\in L(\cM(\widehat{G}),Z)] \le \frac{\E|L(\cM(\widehat{G}),Z)|}{M}.
\]
Substituting this back into inequality \eqref{eq:proof-unconditional} establishes \eqref{eq:witness}.
\end{proof}

\paragraph{Instantiating the method for structural lower bounds.}
To turn \cref{thm:witness} into a concrete lower bound for a specific graph problem, we execute two steps:
\begin{enumerate}
\item \emph{Objective-to-list conversion.} We design the decoder $L$ and establish a structural graph-theoretic lemma proving that any output achieving the claimed macroscopic utility must inevitably include the local witness $W$ in its list with constant probability $p_* > 0$. We concurrently ensure the list size remains bounded by some constant $\ell$.
\item \emph{Graph coupling with targeted edits.} We design the random process generating $(G, W, \widehat{G}, Z)$ such that $\widehat{G}$ obfuscates $W$ (ensuring a massive uncertainty pool $M$), using only a minimal, localized perturbation (yielding an small edit distance $q$). 
\end{enumerate}

\section{Structural lower bounds via witness recovery}\label{sec:lower-bounds}
In this section, we instantiate the witness-recovery framework (\cref{thm:witness}) to establish additive-error lower bounds for both correlation clustering (\cref{thm:intro-cc}) and densest induced subgraph (\cref{thm:intro-density-lower}), including the fixed-rank hypergraph extension of the latter. 
\subsection{Correlation-clustering lower bounds via witness recovery}\label{sec:cc}
This section proves \cref{thm:intro-cc} by applying \cref{thm:witness}. We first introduce the generation of hard-case inputs by constructing perfectly-clusterable graphs (while not imposing structural constraints on the algorithm's output), then illustrate the specific graph coupling $(G, W, \widehat{G}, Z)$ that initializes the witness-recovery framework, and finally prove the $\Omega(n\log n/\epsilon)$ lower bound for the cost of private correlation clustering.

\subsubsection{The graph coupling by balanced swaps}\label{sec:balanced-family}
Fix integers $b \ge 2$ and $s \ge 1$, and let $n = 2bs$. To construct a distribution of hard instances consisting of $b$ equal-sized clusters of size $2s$, we publicly partition the vertex set $V$ into two equal halves. The first half is divided into $b$ disjoint, public \emph{anchor groups} $A_1, \ldots, A_b$, each of size $s$. Because a correlation clustering output is an unlabeled partition, these fixed public groups serve as canonical reference sets that identify the cluster labels $1, \ldots, b$. The second half is a set $U$ of $bs$ \emph{candidate vertices}, whose cluster memberships are assigned secretly; in our witness-recovery experiment, a randomly selected candidate vertex $u \in U$ is evaluated, with its assigned label serving as the witness.

Formally, let $\Theta_{b,s}$ be the set of all \emph{balanced labelings} of $U$ that assign exactly $s$ candidate vertices to each label:
\[
 \Theta_{b,s} = \{\theta : U \to [b] \mid |\theta^{-1}(j)| = s \text{ for every } j \in [b]\}.
\]
Each labeling $\theta \in \Theta_{b,s}$ defines $b$ planted clusters of size $2s$ by pairing each anchor group with its assigned candidates:
\[
 C_j = A_j \cup \theta^{-1}(j), \qquad j \in [b].
\]
We associate to $\theta$ the complete signed graph $G_\theta$ in which a pair of vertices is positive if and only if both endpoints lie in the same planted cluster $C_j$, and negative otherwise. By construction, $\{C_1, \ldots, C_b\}$ is a partition of $V$ with zero disagreements, so $\OPT(G_\theta) = 0$ for every $\theta \in \Theta_{b,s}$. The random input graph $G_\theta$ is obtained by sampling $\theta$ uniformly at random from $\Theta_{b,s}$.

We now construct the graph coupling $(G_\theta, W, G_{\theta'}, Z)$ for the witness-recovery framework. Note that simply erasing the positive edges incident to a candidate vertex $u \in U$ would leave its original cluster with size $2s-1$, allowing the comparison graph to reveal $\theta(u)$ immediately. To \textit{conceal} $\theta(u)$ while preserving exact cluster balance, we instead swap the label of $u\in U$ with that of a random candidate vertex from a different cluster. 

Formally, define the joint witness-recovery experiment as follows:
\begin{enumerate}[label=(\arabic*),nosep]
\item Sample a balanced labeling $\theta$ uniformly from $\Theta_{b,s}$ (yielding the original input graph $G_\theta$).
\item Independently sample a candidate vertex $u$ uniformly from $U$, and set the witness to $W = \theta(u)$ and the auxiliary information to $Z = u$.
\item Sample a second candidate vertex $v$ uniformly from $\{x \in U \mid \theta(x) \neq \theta(u)\}$.
\item Define the comparison labeling $\theta' \in \Theta_{b,s}$ by swapping the labels of $u$ and $v$:
\[
 \theta'(u) = \theta(v), \qquad \theta'(v) = \theta(u), \qquad \theta'(x) = \theta(x) \text{ for all } x \in U \setminus \{u,v\},
\]
and let $G_{\theta'}$ be the corresponding comparison graph.
\end{enumerate}

The next lemma establishes that this swap coupling is distribution-preserving, achieves posterior uncertainty $M = b-1$, and incurs an exact edit distance of $q = 8s-4$.

\begin{lemma}[Swap symmetry and posterior]\label{lem:swap}
In the swap experiment above:
\begin{enumerate}[label=(\roman*),nosep]
\item The pair $(\theta',u)$ is distributed as a uniform balanced labeling in $\Theta_{b,s}$ together with an independent uniform candidate in $U$.
\item Conditional on $(G_{\theta'}, u)$, the original label $\theta(u)$ is uniformly distributed over $[b]\setminus\{\theta'(u)\}$.
\item The edit distance between the original and comparison graphs is exactly
\begin{equation}\label{eq:swap-distance}
 \privdist(G_\theta,G_{\theta'})=8s-4.
\end{equation}
\end{enumerate}
\end{lemma}
\begin{proof}
Let $\mathcal{T} = \{(\eta, u, v) \in \Theta_{b,s} \times U \times U \mid \eta(v) \neq \eta(u)\}$ denote the set of all valid triples. Because every balanced labeling $\eta \in \Theta_{b,s}$ assigns $s$ candidates to each of the $b$ labels, for any fixed $(\eta, u) \in \Theta_{b,s} \times U$ there are exactly $(b-1)s$ eligible choices for $v$. Consequently, the experiment draws $(\theta, u, v)$ uniformly at random from $\mathcal{T}$.

Consider the deterministic map $\Phi(\theta, u, v) = (\theta', u, v)$ that swaps the labels of $u$ and $v$. Swapping preserves balance and keeps the two labels distinct, so $\Phi$ maps $\mathcal{T}$ into $\mathcal{T}$. Moreover, swapping the same two vertices twice restores the original labeling, so $\Phi(\Phi(\theta, u, v)) = (\theta, u, v)$; hence $\Phi$ is an involution and thus a bijection on $\mathcal{T}$. It follows that the image $(\theta', u, v)$ is also uniformly distributed over $\mathcal{T}$.

\paragraph{Proof of (i) and (ii).}
Since $(\theta', u, v)$ is uniform over $\mathcal{T}$ and every pair $(\theta', u) \in \Theta_{b,s} \times U$ has the same number $(b-1)s$ of valid partners $v$, marginalizing out $v$ shows that $(\theta', u)$ is uniform on $\Theta_{b,s} \times U$, proving (i). Furthermore, conditional on $(\theta', u)$, the vertex $v$ is uniform over $\{x \in U \mid \theta'(x) \neq \theta'(u)\}$. Because $\theta'$ is balanced, each of the $b-1$ labels in $[b] \setminus \{\theta'(u)\}$ is assigned to exactly $s$ vertices in this set. Since the original label satisfies $\theta(u) = \theta'(v)$, every label in $[b] \setminus \{\theta'(u)\}$ has conditional probability $s / ((b-1)s) = 1/(b-1)$. Finally, because each public anchor group $A_j$ is nonempty ($s \ge 1$), the graph $G_{\theta'}$ uniquely determines $\theta'$ via the signs between $U$ and $A_1, \ldots, A_b$; thus conditioning on $(G_{\theta'}, u)$ is equivalent to conditioning on $(\theta', u)$, proving (ii).

\paragraph{Proof of (iii).}
Let $j_1 = \theta(u)$ and $j_2 = \theta(v)$ ($j_1 \neq j_2$), and let $C_{j_1}$ and $C_{j_2}$ be their clusters of size $2s$ in $G_\theta$. Only pairs incident to $u$ or $v$ can change sign when moving from $G_\theta$ to $G_{\theta'}$. Notice first that the mutual pair $\{u, v\}$ is negative in both graphs, since $u$ and $v$ lie in distinct clusters before and after the swap. For any vertex $x \in V \setminus \{u, v\}$:
\begin{itemize}[nosep]
\item $\{u, x\}$ flips from positive to negative if $x \in C_{j_1} \setminus \{u\}$ ($2s-1$ vertices), flips from negative to positive if $x \in C_{j_2} \setminus \{v\}$ ($2s-1$ vertices), and remains negative otherwise.
\item Symmetrically, $\{v, x\}$ flips from positive to negative if $x \in C_{j_2} \setminus \{v\}$ ($2s-1$ vertices), flips from negative to positive if $x \in C_{j_1} \setminus \{u\}$ ($2s-1$ vertices), and remains negative otherwise.
\end{itemize}
Because $\{u, v\}$ does not change, the $4s-2$ flipped pairs incident to $u$ and the $4s-2$ flipped pairs incident to $v$ are disjoint. Summing gives exactly $2(4s-2) = 8s-4$ sign flips, establishing \eqref{eq:swap-distance}.
\end{proof}

Next, we turn to design the decoder in our witness-recovery framework that maps any output partition $P \in \cP_n$ to a candidate list of labels for each vertex $u \in U$, relying solely on $P$ and the public anchor groups. Let $P(u)$ denote the block of $P$ containing $u$. We decode the label list of $u$ by collecting every label whose anchor group has a majority in $P(u)$:
\begin{equation}\label{eq:anchor-list}
 L_u(P)=\{j\in[b] \mid |A_j\cap P(u)|>s/2\}.
\end{equation}
Because $P$ is an arbitrary partition, $L_u(P)$ may be empty (if $P(u)$ fails to contain a majority of any anchor group) or contain multiple labels (if $P(u)$ merges several anchor groups). To quantify both the recovery rate and the list size across all candidates, define the number of missed true labels and the aggregate list size by
\[
 m_\theta(P)=|\{u\in U \mid \theta(u)\notin L_u(P)\}|,
 \qquad R(P)=\sum_{u\in U}|L_u(P)|.
\]

The key structural property of this majority decoder is that the clustering objective penalizes both errors simultaneously: missing a candidate's true label and including any false label each incur at least $s/2$ distinct disagreements. Recall that $F_G(P)=\sum_{uv\in E^+}\ind[u\not\sim_Pv] +\sum_{uv\in E^-}\ind[u\sim_Pv]$ is the cost of clustering $P$ on $G$, we show the following:

\begin{lemma}[Disjoint charges for missed and false labels]\label{lem:cc-charging}
For every $\theta\in\Theta_{b,s}$ and every partition $P\in\cP_n$,
\begin{equation}\label{eq:cc-charge}
 F_{G_\theta}(P)\ge\frac s2
 \left(m_\theta(P)+\sum_{u\in U}|L_u(P)\setminus\{\theta(u)\}|\right).
\end{equation}
Consequently,
\begin{equation}\label{eq:cc-lists}
 m_\theta(P)\le\frac{2F_{G_\theta}(P)}s,
 \qquad R(P)\le bs+\frac{2F_{G_\theta}(P)}s.
\end{equation}
\end{lemma}
\begin{proof}
We lower-bound $F_{G_\theta}(P)$ by counting only disagreements on pairs connecting a candidate in $U$ to an anchor in $\bigcup_{j=1}^b A_j$. Because the anchor groups $A_1,\ldots,A_b$ are pairwise disjoint, the sets of pairs $E_{u,j}=\{\{u,a\} : a\in A_j\}$ are pairwise disjoint over all $(u,j)\in U\times[b]$. Thus, summing the disagreements within each $E_{u,j}$ never double-counts any edge. Fix any candidate $u\in U$ and consider two types of decoding errors:
\begin{itemize}
\item \emph{Missed true label ($\theta(u)\notin L_u(P)$).} By \eqref{eq:anchor-list}, at most $s/2$ anchors of $A_{\theta(u)}$ lie inside $P(u)$, so at least $s/2$ anchors of $A_{\theta(u)}$ lie outside $P(u)$. Since every pair in $E_{u,\theta(u)}$ is positive in $G_\theta$, these separated anchors contribute at least $s/2$ disagreements in $E_{u,\theta(u)}$.
\item \emph{False listed label ($j\in L_u(P)\setminus\{\theta(u)\}$).} By \eqref{eq:anchor-list}, there are more than $s/2$ anchors of $A_j$ lie inside $P(u)$. Since every pair in $E_{u,j}$ is negative in $G_\theta$, these co-clustered anchors contribute more than $s/2$ disagreements in $E_{u,j}$.
\end{itemize}
Summing these lower bounds over all $u\in U$ and all corresponding disjoint sets $E_{u,j}$ yields \eqref{eq:cc-charge}.

Discarding the nonnegative false-label sum in \eqref{eq:cc-charge} immediately gives the first inequality in \eqref{eq:cc-lists}. For the second, splitting each list $L_u(P)$ into true and false labels and applying \eqref{eq:cc-charge} gives
\[
 R(P)
 =\sum_{u\in U}|L_u(P)\cap\{\theta(u)\}|+\sum_{u\in U}|L_u(P)\setminus\{\theta(u)\}|
 \le |U|+\frac{2F_{G_\theta}(P)}{s}
 =bs+\frac{2F_{G_\theta}(P)}{s}.\qedhere
\]
\end{proof}

\subsubsection{Applying witness recovery to correlation clustering}
We now combine the charging bounds (\cref{lem:cc-charging}) and the swap coupling (\cref{lem:swap}) within the witness-recovery principle (\cref{thm:witness}). This yields two lower bounds under both standard utility guarantees: expected disagreement cost and constant-probability accuracy.

\begin{theorem}[Finite-parameter expected-cost inequality]\label{thm:cc-expectation}
For any $(\eps,\delta)$-private clustering mechanism $\cM$ on $n=2bs$ vertices, let
\[
 \mu=\E_{\theta\sim\Theta_{b,s}}\E_{P\sim\cM(G_\theta)}F_{G_\theta}(P)
\]
denote its average expected disagreement cost over the balanced family. With $q=8s-4$ and the group-privacy factor $H_q(\eps)=\sum_{j=0}^{q-1}e^{j\eps}$ from \cref{lem:group},
\begin{equation}\label{eq:cc-expected}
 \left(1-\frac{2\mu}{bs^2}\right)_+
 \le e^{q\eps}\frac{bs+2\mu/s}{bs(b-1)}+\delta H_q(\eps).
\end{equation}
In particular, there exists a complete signed graph $G$ with $\OPT(G)=0$ such that $\E F_G(\cM(G))\ge\mu$.
\end{theorem}
\begin{proof}
Instantiate \cref{thm:witness} using the swap coupling of \cref{lem:swap}: set the original input to $G=G_\theta$, the comparison input to $\widehat{G}=G_{\theta'}$, the witness to $W=\theta(u)$, the auxiliary information to $Z=u$, and the decoder to $L(P,u)=L_u(P)$ from \eqref{eq:anchor-list}. By \cref{lem:swap}, this coupling satisfies edit distance $q=8s-4$ and posterior uncertainty $M=b-1$.

Fix $\theta\in\Theta_{b,s}$ and a realized output $P\sim\cM(G_\theta)$. Because the mechanism receives only $G_\theta$, the selected candidate $u$ is uniformly distributed over $U$ independently of $(\theta,P)$. Hence,
\[
 \Pr_u[\theta(u)\in L_u(P)\mid \theta,P]
 =1-\frac{m_\theta(P)}{bs}.
\]
Taking expectations over $\theta$ and $P$, applying the first inequality of \eqref{eq:cc-lists} in \cref{lem:cc-charging}, and using nonnegativity of probability yields
\[
 \Pr[\theta(u)\in L_u(\cM(G_\theta))]
 =1-\frac{\E m_\theta(P)}{bs}
 \ge\left(1-\frac{2\mu}{bs^2}\right)_+.
\]

By \cref{lem:swap}, the comparison pair $(\theta',u)$ is distributed as a uniform labeling in $\Theta_{b,s}$ together with an independent uniform candidate in $U$. Moreover, $P'\sim\cM(G_{\theta'})$ depends only on $G_{\theta'}$ and fresh coins, so $u$ remains uniform on $U$ conditionally on $(\theta',P')$. Averaging over $u$ first and then applying the second inequality of \eqref{eq:cc-lists} gives
\[
 \E|L_u(\cM(G_{\theta'}))|
 =\frac{1}{bs}\E_{\theta',P'}[R(P')]
 \le\frac{bs+2\E_{\theta',P'}[F_{G_{\theta'}}(P')]/s}{bs}
 =\frac{bs+2\mu/s}{bs},
\]
where the last equality holds because $\theta'$ has the same uniform distribution over $\Theta_{b,s}$ as $\theta$, so the expected disagreement cost on $G_{\theta'}$ is also $\mu$.

Substituting the recovery lower bound, the list-size upper bound, $q=8s-4$, and $M=b-1$ into \cref{thm:witness} proves \eqref{eq:cc-expected}. Finally, since $\mu$ is the average of $\E F_{G_\theta}(\cM(G_\theta))$ over $\Theta_{b,s}$ and every $G_\theta$ has $\OPT(G_\theta)=0$, at least one optimum-zero input must have expected cost at least $\mu$.
\end{proof}

To prove the analogous bound for a constant-success guarantee, one cannot use $L_u(P)$ directly: a mechanism that fails with probability $1-p$ could output degenerate partitions (such as a single block containing all vertices) on failed runs, making the comparison list size $\E|L_u(\cM(G_{\theta'}))|$ arbitrarily large. We prevent this by discarding the decoded lists whenever the aggregate list size $R(P)$ exceeds the upper bound implied by a successful run.

\begin{theorem}[Finite-parameter constant-success inequality]\label{thm:cc-success}
Suppose an $(\eps,\delta)$-private clustering mechanism $\cM$ satisfies
\[
 \Pr[F_G(\cM(G))\le\alpha\OPT(G)+\beta]\ge p
\]
on every $n=2bs$ vertex complete signed graph $G$, where $\alpha\ge1$, $\beta\ge0$, and $p\in[0,1]$. Then, with $q=8s-4$ and $H_q(\eps)=\sum_{j=0}^{q-1}e^{j\eps}$,
\begin{equation}\label{eq:cc-probability}
 p\left(1-\frac{2\beta}{bs^2}\right)_+
 \le e^{q\eps}\frac{bs+2\beta/s}{bs(b-1)}+\delta H_q(\eps).
\end{equation}
It suffices that the stated utility guarantee holds on every $G_\theta$ in the balanced family.
\end{theorem}
\begin{proof}
Set the list-size threshold $R_0=bs+2\beta/s$, and define the truncated decoder
\[
 \widetilde L_u(P)=
 \begin{cases}
  L_u(P) & \text{if } R(P)\le R_0,\\
  \varnothing & \text{otherwise.}
 \end{cases}
\]
Because $R(P)=\sum_{x\in U}|L_x(P)|$ depends only on the output partition $P$ and the public anchor groups, $\widetilde L_u(P)$ is a valid decoder with auxiliary information $Z=u$. We apply \cref{thm:witness} to the same swap coupling as in \cref{thm:cc-expectation}, with $q=8s-4$ and $M=b-1$.

We first lower-bound the recovery probability on the original input. Fix any $\theta\in\Theta_{b,s}$. Since $\OPT(G_\theta)=0$, the utility guarantee ensures that the success event $\mathcal{E}=\{F_{G_\theta}(P)\le\beta\}$ occurs with probability at least $p$ over $P\sim\cM(G_\theta)$. Whenever $\mathcal{E}$ holds, \cref{lem:cc-charging} guarantees both $R(P)\le bs+2\beta/s=R_0$ (so the truncation does not trigger, i.e., $\widetilde L_u(P)=L_u(P)$ for every $u\in U$) and $m_\theta(P)\le 2\beta/s$. Because $u\in U$ is independent of $(\theta,P)$ and uniform, on the event $\mathcal{E}$ we have
\[
 \Pr_u[\theta(u)\in\widetilde L_u(P)\mid \theta,P]
 =1-\frac{m_\theta(P)}{bs}
 \ge\left(1-\frac{2\beta}{bs^2}\right)_+.
\]
Averaging over $P$ and $\theta$ therefore gives
\[
 \Pr[\theta(u)\in\widetilde L_u(\cM(G_\theta))]
 \ge \Pr[\mathcal{E}]\cdot\left(1-\frac{2\beta}{bs^2}\right)_+
 \ge p\left(1-\frac{2\beta}{bs^2}\right)_+.
\]

By \cref{lem:swap}, the candidate $u$ is uniform over $U$ independently of $(\theta',P')$ where $P'\sim\cM(G_{\theta'})$. For \emph{every} realized output partition $P'$, averaging over $u$ deterministically bounds the list size:
\[
 \E_u\bigl[|\widetilde L_u(P')|\;\big|\;\theta',P'\bigr]
 =\frac{1}{bs}\sum_{u\in U}|\widetilde L_u(P')|
 =\frac{\ind[R(P')\le R_0]\,R(P')}{bs}
 \le \frac{R_0}{bs}
 =\frac{bs+2\beta/s}{bs}.
\]
Taking expectations over $(\theta',P')$ yields $\E|\widetilde L_u(\cM(G_{\theta'}))|\le (bs+2\beta/s)/(bs)$. Substituting these bounds into \cref{thm:witness} establishes \eqref{eq:cc-probability}.
\end{proof}

\subsubsection{The hardness of private correlation clustering}
We now instantiate the inequalities of \cref{thm:cc-expectation,thm:cc-success} to obtain the final $\Omega(n\log n/\eps)$ lower bound. We first choose the cluster parameter $s$ on the scale $\Theta(\log b/\eps)$ so that both right-hand terms vanish for graphs of size $n=2bs$ (\cref{cor:cc-finite}), and then lift the bound to arbitrary sufficiently large vertex number $N$ via a negative-edge padding argument (\cref{cor:cc-asymptotic}).
\begin{corollary}[Quantitative optimum-zero lower bound]\label{cor:cc-finite}
For all sufficiently large integers $b$, suppose
\[
 \frac{\log b}{b}\le\eps\le1,\qquad
 0\le\delta\le b^{-2},\qquad
 s=\left\lceil\frac{\log b}{16\eps}\right\rceil,
 \qquad n=2bs.
\]
Then for every $(\eps,\delta)$-private clustering mechanism $\cM$ on $n$-vertex complete signed graphs:
\begin{enumerate}[label=(\roman*),nosep]
\item There exists an input $G$ with $\OPT(G)=0$ such that
\[
 \E F_G(\cM(G))>\frac{bs^2}{8}
 =\frac{ns}{16}\ge\frac{n\log b}{256\eps}.
\]
\item For any $\alpha\ge1$ and $\beta\ge0$, if $\cM$ guarantees $\Pr[F_G(\cM(G))\le\alpha\OPT(G)+\beta]\ge2/3$ on every $n$-vertex input $G$, then necessarily $\beta>bs^2/8\ge\frac{n\log b}{256\eps}$.
\end{enumerate}
\end{corollary}
\begin{proof}
We first upper-bound the privacy factors in \cref{thm:cc-expectation,thm:cc-success} for $q=8s-4$. Note that $s=\left\lceil\frac{\log b}{16\eps}\right\rceil < \frac{\log b}{16\eps} + 1$, which implies
\[
 q = 8s - 4 < \frac{\log b}{2\eps} + 4.
\]
Using $\eps\le1$, it follows that $q\eps < \frac12\log b + 4$ and hence $e^{q\eps} \le e^4 b^{1/2}$. Moreover, the lower bound $\eps\ge(\log b)/b$ gives $\frac{\log b}{2\eps}\le b/2$, so $q \le b/2 + 4$. Combining this with $H_q(\eps)=\sum_{j=0}^{q-1}e^{j\eps}\le q e^{q\eps}$ and $\delta\le b^{-2}$, the additive group-privacy term satisfies
\[
 \delta H_q(\eps)
 \le \delta q e^{q\eps}
 \le b^{-2}\!\left(\frac{b}{2}+4\right)e^4 b^{1/2}
 = O(b^{-1/2}).
\]

We next show the expected cost. Suppose for contradiction that the average expected cost $\mu$ in \cref{thm:cc-expectation} satisfies $\mu\le bs^2/8$. Then the left-hand side of \eqref{eq:cc-expected} is at least $1 - 2\mu/(bs^2) \ge 3/4$. On the right-hand side, $2\mu/s \le bs/4$, so the first term is at most
\[
 e^{q\eps}\frac{bs+bs/4}{bs(b-1)}
 = \frac{5e^{q\eps}}{4(b-1)}
 \le \frac{5e^4 b^{1/2}}{4(b-1)}
 = O(b^{-1/2}).
\]
Together with $\delta H_q(\eps)=O(b^{-1/2})$, the entire right-hand side of \eqref{eq:cc-expected} is $O(b^{-1/2})$, which falls below $3/4$ for sufficiently large $b$, a contradiction. Therefore $\mu > bs^2/8$, and \cref{thm:cc-expectation} yields an optimum-zero input $G$ with
\[
 \E F_G(\cM(G)) \ge \mu > \frac{bs^2}{8} = \frac{ns}{16} \ge \frac{n\log b}{256\eps},
\]
where the equality uses $n=2bs$ and the last inequality uses $s\ge(\log b)/(16\eps)$.

Similarly, if a mechanism satisfies the guarantee of \cref{thm:cc-success} with $p\ge2/3$ and $\beta\le bs^2/8$, then the left-hand side of \eqref{eq:cc-probability} is at least $\frac23(1 - \frac14) = \frac12$, whereas both right-hand terms are upper bounded by $O(b^{-1/2})$. This again yields a contradiction for all sufficiently large $b$, forcing $\beta>bs^2/8$.
\end{proof}

\begin{corollary}[Complete-graph clustering lower bound]\label{cor:cc-asymptotic}
There is a universal constant $c_0>0$ such that, for every fixed $0<\eps\le1$ and all sufficiently large $N$ (where the threshold on $N$ may depend on $\eps$), every $(\eps,\delta)$-private mechanism $\cM$ on $N$-vertex complete signed graphs with $0\le\delta\le N^{-2}$ has an optimum-zero input with expected cost at least $c_0N\log N/\eps$. Likewise, any guarantee $\Pr[F_G(\cM(G))\le\alpha\OPT(G)+\beta]\ge2/3$ on all $N$-vertex inputs requires $\beta\ge c_0N\log N/\eps$, regardless of the multiplicative factor $\alpha\ge1$.
\end{corollary}
\begin{proof}
Given $N$ and a fixed $0<\eps\le1$, choose the sub-instance parameters
\[
 b=\left\lfloor\frac{\eps N}{32\log N}\right\rfloor,
 \qquad s=\left\lceil\frac{\log b}{16\eps}\right\rceil,
 \qquad n_0=2bs.
\]
As $N\to\infty$ with $\eps$ fixed, we have $b\to\infty$, $\log b = (1-o(1))\log N$, $\frac{\log b}{b}\to0\le\eps$, and
\[
 n_0 = 2bs = 2\cdot(1+o(1))\frac{\eps N}{32\log N}\cdot\frac{\log N}{16\eps}
 = (1+o(1))\frac{N}{256}.
\]
Hence, for all sufficiently large $N$ (depending on $\eps$), $b$ exceeds the threshold of \cref{cor:cc-finite}, $\frac{\log b}{b}\le\eps$, $b\le N$ (so $\delta\le N^{-2}\le b^{-2}$), and
\[
 \frac{N}{512} \le n_0 \le N,
 \qquad \log b \ge \frac{\log N}{2}.
\]

We then reduce from $n_0$ vertices to $N$ vertices by padding. For any $n_0$-vertex complete signed graph $G$ on $[n_0]$, construct an $N$-vertex complete signed graph $\widetilde G$ on $[N]$ by preserving all edge signs within $[n_0]$ and setting every pair incident to any dummy vertex in $[N]\setminus[n_0]$ to negative. Observe two properties of this embedding:
\begin{enumerate}[label=(\roman*),nosep]
\item \emph{Adjacency and optimum preservation.} Flipping one pair in $G$ flips the exact same pair in $\widetilde G$. Moreover, if $\OPT(G)=0$, extending a zero-cost partition of $G$ by placing each dummy vertex in $[N]\setminus[n_0]$ into its own singleton block yields a zero-cost partition of $\widetilde G$; thus $\OPT(\widetilde G)=0$.
\item \emph{Cost monotonicity under restriction.} Given any partition $\widetilde P$ of $[N]$, let $P = \widetilde P|_{[n_0]}$ be its restriction to $[n_0]$. Because all pairs inside $[n_0]$ retain both their signs and their co-clustering relations, dropping pairs involving $[N]\setminus[n_0]$ can only decrease disagreement cost: $F_G(P)\le F_{\widetilde G}(\widetilde P)$.
\end{enumerate}

Define an induced mechanism $\widetilde\cM$ on $n_0$-vertex graphs by running $\cM$ on the padded graph $\widetilde G$ and returning the restricted partition $\cM(\widetilde G)|_{[n_0]}$. Because the embedding preserves single-edge adjacency (\cref{def:dp}) and restriction is data-independent post-processing (\cref{lem:postprocess}), $\widetilde\cM$ is $(\eps,\delta)$-DP on $n_0$-vertex complete signed graphs.

Applying \cref{cor:cc-finite} to $\widetilde\cM$ yields an $n_0$-vertex input $G$ with $\OPT(G)=0$ satisfying $\E F_G(\widetilde\cM(G)) > \frac{n_0\log b}{256\eps}$. Let $\widetilde G$ be the $N$-vertex padded graph constructed from $G$. By properties~(i) and~(ii) of the embedding, we have $\OPT(\widetilde G)=0$ and
\[
 \E F_{\widetilde G}(\cM(\widetilde G))
 \ge \E F_G(\widetilde\cM(G))
 > \frac{n_0\log b}{256\eps}
 \ge \frac{(N/512)\cdot(\log N/2)}{256\eps}
 = \frac{N\log N}{262144\eps},
\]
which establishes the expected-cost lower bound in \cref{cor:cc-asymptotic} with $c_0 = 1/262144$.

For the constant-success assertion, suppose $\cM$ guarantees $\Pr[F_{\widetilde G}(\cM(\widetilde G))\le\alpha\OPT(\widetilde G)+\beta]\ge2/3$ on every $N$-vertex input. Then for every $n_0$-vertex graph $G$ with $\OPT(G)=0$, we have $\OPT(\widetilde G)=0$ and hence
\[
 \Pr[F_G(\widetilde\cM(G))\le\beta]
 \ge \Pr[F_{\widetilde G}(\cM(\widetilde G))\le\beta]
 \ge \frac23.
\]
In particular, $\widetilde\cM$ satisfies the hypothesis of \cref{thm:cc-success} with $p=2/3$ on the balanced family, so \cref{cor:cc-finite} forces $\beta > \frac{n_0\log b}{256\eps} \ge c_0 N\log N/\eps$, independently of $\alpha$.
\end{proof}

\subsection{Densest-subgraph lower bounds via witness recovery}\label{sec:density-lower}
This section proves \cref{thm:intro-density-lower}, together with its extension to fixed-rank hypergraphs, by applying \cref{thm:witness}. Following the same blueprint as \cref{sec:cc}, we first construct a planted-clique family of hard instances, specify the vertex-deletion coupling $(G, W, \widehat{G}, Z)$ and its list decoder, and then derive the $\Omega(\log n/\eps)$ lower bounds for private densest subgraph detection.

\subsubsection{The hypergraph coupling by vertex deletion}
Consider a hypergraph $H = (V,E)$ where $|V| = n$ and $E \subseteq {V\choose d}$. Fix integers $2 \le d \le k \le n$. For each $k$-element subset $B \subseteq V$, define the planted-clique $d$-uniform hypergraph $H_B = (V, E_B)$ whose hyperedge set is $E_B = \binom{B}{d}$; all vertices outside $B$ are isolated. Set
\begin{equation}\label{eq:clique-density}
 q_k = \binom{k-1}{d-1}, \qquad
 \mu_k = \rho^*(H_B) = \frac{\binom{k}{d}}{k} = \frac{q_k}{d}.
\end{equation}
To verify that $\rho^*(H_B) = \mu_k$, observe that for any nonempty $S \subseteq V$ with $t = |S \cap B|$, the induced hyperedge count is $e_{H_B}(S) = \binom{t}{d}$ (which vanishes for $t < d$). If $t \ge d$, then $|S| \ge t$ gives
\[
 \rho_{H_B}(S)
 = \frac{\binom{t}{d}}{|S|}
 \le \frac{\binom{t}{d}}{t}
 = \frac{1}{d}\binom{t-1}{d-1}
 \le \frac{1}{d}\binom{k-1}{d-1}
 = \mu_k,
\]
with equality attained at $S = B$.

We now construct the coupling $(H_B, W, H_C, Z)$ for the witness-recovery framework. Note that to \textit{hide} a member in the densest subgraph, simply deleting only the hyperedges incident to the marked vertex makes it indistinguishable from the remaining isolated vertices. Formally, we define the joint witness-recovery experiment as follows:
\begin{enumerate}[label=(\arabic*),nosep]
\item Sample a $k$-subset $B \subseteq V$ uniformly from $\binom{V}{k}$, yielding the original input hypergraph $G = H_B$.
\item Independently sample a marked vertex $v$ uniformly from $B$, and set the witness to $W = v$ and the auxiliary information to $Z = C := B \setminus \{v\}$.
\item Obtain the comparison hypergraph $\widehat{G} = H_C$ by deleting all hyperedges incident to $v$ (so $H_C$ has hyperedge set $\binom{C}{d}$, which is empty when $k=d$).
\end{enumerate}

The next lemma records the posterior uncertainty $M = n - k + 1$ and the exact edit distance $q = q_k$ of this coupling.

\begin{lemma}[Deletion posterior and edit distance]\label{lem:density-coupling}
In the vertex-deletion experiment above:
\begin{enumerate}[label=(\roman*),nosep]
\item Conditional on $(H_C, C)$, the marked vertex $v$ is uniformly distributed over $V \setminus C$, a set of size $n - k + 1$.
\item The edit distance between the original and comparison hypergraphs is exactly $\privdist(H_B, H_C) = q_k$.
\end{enumerate}
\end{lemma}
\begin{proof}
The map $(B, v) \mapsto (B \setminus \{v\}, v)$ is a bijection between $\{(B, v) : B \in \binom{V}{k},\, v \in B\}$ and $\{(C, v) : C \in \binom{V}{k-1},\, v \in V \setminus C\}$. Since $(B, v)$ is uniform on the former set, $(C, v)$ is uniform on the latter. Because $H_C$ is a deterministic function of $C$, conditioning on $(H_C, C)$ is equivalent to conditioning on $C$, under which $v$ is uniform over $V \setminus C$ of size $n - (k-1) = n - k + 1$. For (ii), $H_B$ and $H_C$ differ precisely on the $d$-subsets of $B$ that contain $v$; there are $\binom{k-1}{d-1} = q_k$ such hyperedges.
\end{proof}

Next, we design the decoder $L$ for a given approximation parameter $\alpha \ge 1$. Because a mechanism may return any nonempty vertex set $S \subseteq V$ (including $S = V$, which would trivially contain $v$), we truncate oversized outputs:
\[
 L(S, C) =
 \begin{cases}
  S & \text{if } |S| \le 2\alpha k,\\
  \varnothing & \text{otherwise.}
 \end{cases}
\]
This decoder depends only on the mechanism's output $S$ and the public parameters $\alpha, k$, and deterministically bounds the list size by $2\alpha k$. The following structural lemma shows that any sufficiently dense output on $H_B$ both survives truncation and contains a constant fraction of $B$.

\begin{lemma}[Density forces a short, informative list]\label{lem:density-decoder}
Fix $\alpha \ge 1$. If a nonempty vertex set $S \subseteq V$ satisfies $\rho_{H_B}(S) \ge \mu_k/(2\alpha)$, then
\begin{equation}\label{eq:density-decoder}
 |S| \le 2\alpha k, \qquad
 \frac{|S \cap B|}{k} \ge (2\alpha)^{-1/(d-1)}.
\end{equation}
\end{lemma}
\begin{proof}
Write $s = |S|$ and $t = |S \cap B|$. Since $e_{H_B}(S) = \binom{t}{d} \le \binom{k}{d} = k\mu_k$, the density assumption gives
\[
 \frac{\mu_k}{2\alpha} \le \rho_{H_B}(S) \le \frac{k\mu_k}{s},
\]
which rearranges to $s \le 2\alpha k$. Positivity of $\rho_{H_B}(S)$ implies $t \ge d$, and using $s \ge t$ yields
\[
 \frac{1}{d}\binom{t-1}{d-1}
 = \frac{\binom{t}{d}}{t}
 \ge \rho_{H_B}(S)
 \ge \frac{\mu_k}{2\alpha}
 = \frac{1}{2\alpha d}\binom{k-1}{d-1}.
\]
Because $d \le t \le k$, each integer $1 \le i \le d-1$ satisfies $(t-i)/(k-i) \le t/k$. Taking the product over $i$ gives
\[
 \frac{1}{2\alpha}
 \le \frac{\binom{t-1}{d-1}}{\binom{k-1}{d-1}}
 = \prod_{i=1}^{d-1}\frac{t-i}{k-i}
 \le \left(\frac{t}{k}\right)^{d-1}.
\]
Raising both sides to the power $1/(d-1)$ proves the second inequality in \eqref{eq:density-decoder}.
\end{proof}

\subsubsection{Applying witness recovery to densest subgraph}
Combining \cref{lem:density-coupling,lem:density-decoder} within \cref{thm:witness} directly yields a finite-parameter obstruction for private densest subgraph release.

\begin{theorem}[Density obstruction]\label{thm:density-finite}
Let $2 \le d \le k \le n$, $\alpha \ge 1$, and $p \in [0,1]$. Suppose an $(\eps,\delta)$-hyperedge-private mechanism $\cM$ returns a nonempty set $S \subseteq V$ such that, on every $n$-vertex $d$-uniform hypergraph $H$,
\[
 \Pr[\rho_H(\cM(H)) \ge \rho^*(H)/\alpha - \beta] \ge p.
\]
If $\beta \le q_k/(2d\alpha)$, then, with $H_{q_k}(\eps) = \sum_{j=0}^{q_k-1} e^{j\eps}$ from \cref{lem:group},
\begin{equation}\label{eq:density-finite}
 p(2\alpha)^{-1/(d-1)}
 \le e^{\eps q_k}\frac{2\alpha k}{n-k+1} + \delta H_{q_k}(\eps).
\end{equation}
It suffices that the stated utility guarantee holds on every planted input $H_B$.
\end{theorem}
\begin{proof}
Instantiate \cref{thm:witness} using the vertex-deletion coupling $(H_B, v, H_C, C)$ and the truncated decoder $L(S, C)$ defined above. By \cref{lem:density-coupling}, the coupling has edit distance $q = q_k$ and posterior uncertainty $M = n - k + 1$.

To lower-bound the recovery probability on $H_B$, fix any $k$-set $B \in \binom{V}{k}$. Since $\rho^*(H_B) = \mu_k = q_k/d$ and $\beta \le \mu_k/(2\alpha)$, the utility guarantee ensures that the success event $\mathcal{E} = \{\rho_{H_B}(S) \ge \mu_k/(2\alpha)\}$ occurs with probability at least $p$ over $S \sim \cM(H_B)$. On $\mathcal{E}$, \cref{lem:density-decoder} guarantees $|S| \le 2\alpha k$ (so $L(S,C) = S$) and $|S \cap B|/k \ge (2\alpha)^{-1/(d-1)}$. Because $\cM$ receives only $H_B$, the marked vertex $v$ is uniform in $B$ independently of $S$ conditional on $B$. Hence,
\[
 \Pr[v \in L(\cM(H_B), C) \mid B]
 \ge \Pr[\mathcal{E} \mid B] \cdot (2\alpha)^{-1/(d-1)}
 \ge p(2\alpha)^{-1/(d-1)},
\]
and averaging over $B$ preserves the same lower bound unconditionally.

On the comparison input $H_C$, the truncated decoder deterministically satisfies $|L(S', C)| \le 2\alpha k$ for every output $S'$, so $\E|L(\cM(H_C), C)| \le 2\alpha k$. Substituting these bounds together with $q = q_k$ and $M = n - k + 1$ into \cref{thm:witness} proves \eqref{eq:density-finite}.
\end{proof}

We now choose $k$ so that $q_k = \Theta(\log n/\eps)$, making the right-hand side of \eqref{eq:density-finite} vanish and establishing the logarithmic lower bound under both constant-success and expected-density guarantees.

\begin{corollary}[Logarithmic lower bound]\label{cor:density-asymptotic}
Fix $d \ge 2$, $\alpha \ge 1$, $p \in (0,1]$, and $c > 0$, and put $a = \min\{1,c\}$. For all sufficiently large $n$, if
\begin{equation}\label{eq:density-regime}
 n^{-a/4} \le \eps \le 1, \qquad 0 \le \delta \le n^{-c},
\end{equation}
then every $(\eps,\delta)$-hyperedge-private mechanism satisfying the guarantee of \cref{thm:density-finite} requires
\[
 \beta = \Omega_{d,\alpha,p,c}(\log n/\eps).
\]
The same lower bound holds for the expected utility $\E\rho_H(\cM(H)) \ge \rho^*(H)/\alpha - \beta$ on every input $H$.
\end{corollary}
\begin{proof}
Set
\[
 t = \left(\frac{(d-1)!\,a\log n}{8\eps}\right)^{1/(d-1)},
 \qquad k = 1 + \lfloor t \rfloor.
\]
Since $\eps \le 1$, we have $t \to \infty$ uniformly over \eqref{eq:density-regime} as $n \to \infty$. Because $\lfloor t \rfloor \le t$, we always have
\[
 q_k = \binom{\lfloor t \rfloor}{d-1} \le \frac{\lfloor t \rfloor^{d-1}}{(d-1)!} \le \frac{t^{d-1}}{(d-1)!} = \frac{a\log n}{8\eps},
\]
and since $q_k = (1 - o(1))t^{d-1}/(d-1)!$, for all sufficiently large $n$ we obtain
\begin{equation}\label{eq:q-bounds}
 \frac{a\log n}{16\eps} \le q_k \le \frac{a\log n}{8\eps}.
\end{equation}
Using $\eps \ge n^{-a/4}$, we also have $k = O_d\bigl((n^{a/4}\log n)^{1/(d-1)}\bigr) = o(n)$ (as $a \le 1$ and $d \ge 2$), so $d \le k \le n/2$ for large $n$.

Suppose first that the constant-success guarantee of \cref{thm:density-finite} holds with $\beta \le q_k/(2d\alpha)$. Then \eqref{eq:density-finite} applies, and \eqref{eq:q-bounds} gives $e^{\eps q_k} \le n^{a/8}$. Using $n - k + 1 \ge n/2$, the first right-hand term of \eqref{eq:density-finite} is bounded by
\[
 e^{\eps q_k}\frac{2\alpha k}{n - k + 1}
 = O_{d,\alpha}\!\left(\frac{n^{a/8} \cdot n^{a/(4(d-1))}(\log n)^{1/(d-1)}}{n}\right)
 = o(1),
\]
because the exponent of $n$ is $a/8 + a/(4(d-1)) - 1 \le 1/8 + 1/4 - 1 = -5/8$. Using $H_{q_k}(\eps) \le q_k e^{\eps q_k}$, $\delta \le n^{-c}$, and $q_k \le \frac{a}{8}n^{a/4}\log n$, the second term is bounded by
\[
 \delta H_{q_k}(\eps)
 \le \delta q_k e^{\eps q_k}
 = O\bigl(n^{-c + 3a/8}\log n\bigr)
 = o(1),
\]
since $a \le c$ implies $-c + 3a/8 \le -5a/8 < 0$. Thus the right-hand side of \eqref{eq:density-finite} vanishes as $n \to \infty$, contradicting the fixed positive left-hand side $p(2\alpha)^{-1/(d-1)}$. Therefore $\beta > q_k/(2d\alpha) \ge \frac{a\log n}{32d\alpha\eps}$.

For the expected-density guarantee, suppose for contradiction that $\beta \le \mu_k/(4\alpha) = q_k/(4d\alpha)$. For any planted input $H_B$, the random variable $Y = \rho_{H_B}(\cM(H_B))$ lies in $[0, \mu_k]$ and satisfies $\E Y \ge \mu_k/\alpha - \beta \ge 3\mu_k/(4\alpha)$. Applying the Markov inequality to $Y$ at threshold $\mu_k/(2\alpha)$ gives
\[
 \Pr\!\left[\rho_{H_B}(\cM(H_B)) \ge \frac{\mu_k}{2\alpha}\right]
 \ge \frac{\E Y - \mu_k/(2\alpha)}{\mu_k}
 \ge \frac{1}{4\alpha}.
\]
Equivalently, $\cM$ satisfies the probability guarantee of \cref{thm:density-finite} on every planted input $H_B$ with success probability $p' = 1/(4\alpha)$ and additive error $\beta' = \mu_k/(2\alpha) = q_k/(2d\alpha)$. Applying \cref{thm:density-finite} yields \eqref{eq:density-finite} with left-hand side $(4\alpha)^{-1}(2\alpha)^{-1/(d-1)} > 0$ and the exact same $o(1)$ right-hand side, a contradiction for large $n$. Hence $\beta > q_k/(4d\alpha) \ge \frac{a\log n}{64d\alpha\eps}$.
\end{proof}

For ordinary graphs ($d = 2$), \eqref{eq:density-finite} takes the particularly transparent form
\[
 \frac{p}{2\alpha} \le
 e^{(k-1)\eps}\frac{2\alpha k}{n-k+1}
 + \delta\sum_{j=0}^{k-2}e^{j\eps},
 \qquad \text{provided } \beta \le \frac{k-1}{4\alpha}.
\]
Notice that this $\Omega(\log n/\eps)$ lower bound is specific to releasing a dense vertex set: releasing only the size of optimum $\rho^*(H)$ admits an additive error of $O(1/\eps)$ by additive noise mechanisms (\cref{lem:density-sensitivity,lem:laplace-priv,lem:laplace-tail}).

\section{A matching pure-private algorithm for densest subgraph}\label{sec:density-algorithm}
We now complement \cref{cor:density-asymptotic} with a polynomial-time pure $\eps$-hyperedge-private algorithm that achieves additive error $O(d\log n/\eps)$ with no multiplicative loss. Standard private selection over all $2^n - 1$ nonempty vertex subsets incurs $O(n/\eps)$ error via the exponential mechanism (\cref{lem:exponential-utility}), whereas perturbing all $\binom{n}{d}$ hyperedge coordinates directly overwhelms the objective. To avoid both bottlenecks, we linearize the density objective around a privately estimated threshold $\lambda$ and apply the shifting framework of Chandra, Dinitz, Fan, and Zou~\cite{CDFZ26} to perturb only $n$ auxiliary vertex rewards. 

\subsection{Vertex rewards as a dominating set}
We first recall the real-domain, finite-output specialization of the shifting framework~\cite{CDFZ26}, where adjacency on $\R^N$ is the single-coordinate relation in \cref{def:adjacency}.

\begin{definition}[Dominating set; {\cite[Definition~11]{CDFZ26}}]\label{def:dominating-set}
Let $f:\R^N\to\mathcal Y$ be measurable, with $\mathcal Y$ finite, and fix $s\ge0$. A coordinate subset $J\subseteq[N]$ is a \emph{dominating set of sensitivity $s$} if, for every signed coordinate perturbation $h=t\mathbf e_i$ with $0<|t|\le1$, there exists a correction map $a_h:\mathcal Y\to\R^N$ supported on $J$ with $\|a_h(y)\|_1\le s$ for all $y\in\mathcal Y$ such that
\[
 f\bigl(x+h+a_h(f(x))\bigr)=f(x)\qquad\text{for every }x\in\R^N.
\]
Crucially, the compensating shift $a_h(f(x))$ may depend on the current output $f(x)$ and the perturbation $h$, but not otherwise on $x$.
\end{definition}

\begin{theorem}[Shifting mechanism; {\cite[Theorem~12]{CDFZ26}}]\label{thm:shifting}
Suppose $f:\R^N\to\mathcal Y$ admits a dominating set $J$ of sensitivity $s>0$. For $\eps_0>0$, sample independent $Z_j\sim\Lap(s/\eps_0)$ for $j\in J$ and set $Z_j=0$ for $j\notin J$. Then the mechanism $x\mapsto f(x+Z)$ is pure $\eps_0$-DP on $\R^N$.
\end{theorem}

To bring hypergraph subset optimization into this framework, we augment the hyperedge indicator vector with an auxiliary vector of vertex rewards. Fix a nonempty public family $\cF\subseteq2^V$, a public set function $c:\cF\to\R$, and a public total order on $\cF$ to break ties. For hyperedge weights $w\in\R^{\binom Vd}$ and vertex rewards $b\in\R^V$, define $f(w,b)$ to be the first maximizer in the tie order of
\begin{equation}\label{eq:augmented-objective}
 F_{w,b}(S)=c(S)+\sum_{e\in\binom Vd}w_e\ind[e\subseteq S]+\sum_{v\in S}b_v,
 \qquad S\in\cF.
\end{equation}
Because $\cF$ is finite and each score $F_{w,b}(S)$ is affine in $(w,b)$, the selector $f$ is measurable. An actual hypergraph $H$ corresponds to the input $(w_H,0)$, where $w_H\in\{0,1\}^{\binom Vd}$ is its incidence vector; extending $f$ to arbitrary real vectors $(w,b)$ serves to satisfy the domain hypothesis of \cref{thm:shifting}.

The structural observation below shows that any single-hyperedge change can be neutralized, relative to the current optimizer $S$, by adjusting the rewards of at most $d$ vertices.

\begin{lemma}[Dominating vertex coordinates]\label{lem:dominating}
For the selector $f$ defined by \eqref{eq:augmented-objective}, the $n$ vertex-reward coordinates form a dominating set of sensitivity at most $d$.
\end{lemma}
\begin{proof}
Fix $(w,b)\in\R^{\binom Vd}\times\R^V$ and let $S=f(w,b)$. If an auxiliary vertex coordinate $b_v$ changes by $t\in[-1,1]\setminus\{0\}$, setting the correction to $-t\mathbf e_v$ cancels the perturbation identically with $\ell_1$ norm $|t|\le1\le d$.

Now suppose a single hyperedge coordinate $w_e$ changes to $w'_e=w_e\pm t$ for some $t\in(0,1]$, leaving all other coordinates of $w$ unchanged. We construct a vertex-reward correction $a\in\R^V$ depending only on $S$ and the signed change $(e,\pm t)$ so that the score shift $g(R):=F_{w',b+a}(R)-F_{w,b}(R)$ satisfies $g(R)\le g(S)$ for every $R\in\cF$:
\begin{itemize}[nosep]
\item \emph{Increase on a contained hyperedge ($w'_e=w_e+t$, $e\subseteq S$).} Take $a=0$. Then $$g(R)=t\ind[e\subseteq R]\le t=g(S).$$
\item \emph{Increase on an uncontained hyperedge ($w'_e=w_e+t$, $e\nsubseteq S$).} Let $v$ be the first vertex of $e\setminus S$ in a fixed public order on $V$, and set $a=-t\mathbf e_v$. Any set $R$ that contains $e$ must also contain $v$, so the penalty offsets the new weight:
\[
 g(R)=t\bigl(\ind[e\subseteq R]-\ind[v\in R]\bigr)\le0=g(S).
\]
\item \emph{Decrease on an uncontained hyperedge ($w'_e=w_e-t$, $e\nsubseteq S$).} Take $a=0$. Then $$g(R)=-t\ind[e\subseteq R]\le0=g(S).$$
\item \emph{Decrease on a contained hyperedge ($w'_e=w_e-t$, $e\subseteq S$).} Reward every endpoint of $e$ by setting $a=t\sum_{v\in e}\mathbf e_v$. Then $g(S)=t(-1+d)=t(d-1)$, while for any $R\in\cF$,
\[
 g(R)=t\bigl(-\ind[e\subseteq R]+|R\cap e|\bigr)\le t(d-1)=g(S),
\]
since $|R\cap e|=d$ whenever $e\subseteq R$ and $|R\cap e|\le d-1$ otherwise.
\end{itemize}
In all four cases, $g(R)\le g(S)$ for every $R\in\cF$. Because $S=f(w,b)$ is the first maximizer of $F_{w,b}$, every candidate $R$ preceding $S$ in the tie order satisfies $F_{w,b}(R)<F_{w,b}(S)$ and hence $F_{w',b+a}(R)<F_{w',b+a}(S)$, while every candidate following $S$ satisfies $F_{w,b}(R)\le F_{w,b}(S)$ and hence $F_{w',b+a}(R)\le F_{w',b+a}(S)$. Thus $f(w',b+a)=S$. Finally, each correction is supported on the vertex coordinates, depends only on $(S,e,\pm t)$, and has $\|a\|_1\le dt\le d$.
\end{proof}

\begin{corollary}[Private exact selector]\label{cor:selector}
For independent vertex rewards $Z_v\sim\Lap(d/\eps_0)$ ($v\in V$), the mechanism $H\mapsto f(w_H,Z)$ is pure $\eps_0$-hyperedge-DP.
\end{corollary}
\begin{proof}
By \cref{lem:dominating,thm:shifting}, the map $(w,b)\mapsto f(w,b+Z)$ is pure $\eps_0$-DP on $\R^{\binom Vd}\times\R^V$. Restricting the input to $(w_H,0)$ preserves privacy under hyperedge adjacency, since neighboring hypergraphs map to neighboring incidence vectors $w_H$.
\end{proof}

\subsection{Private threshold reduction and utility analysis}
For any fixed threshold $\lambda\in\R$ and vertex rewards $z\in\R^V$, define the perturbed surplus objective
\begin{equation}\label{eq:surplus}
 Q_{H,\lambda,z}(S)=e_H(S)-\lambda|S|+\sum_{v\in S}z_v,
 \qquad S\subseteq V,
\end{equation}
with $Q_{H,\lambda,z}(\varnothing)=0$, and fix a public lexicographic tie order on $2^V$. Maximizing $Q_{H,\lambda,Z}$ via \cref{cor:selector} is pure private for any fixed $\lambda$, but the quality of its output hinges on choosing $\lambda$ close to $\rho^*(H)$: if $\lambda$ is too large, the empty set wins; if $\lambda$ is too small, a positive-surplus set need not be dense. Fortunately, the numerical optimum $\rho^*(H)$ has low sensitivity and can be estimated privately with half of the privacy budget.

\begin{lemma}[Sensitivity of optimal density]\label{lem:density-sensitivity}
The statistic $\rho^*(H)$ has hyperedge sensitivity at most $1/d$.
\end{lemma}
\begin{proof}
Inserting or deleting one hyperedge $e$ alters $\rho_H(S)$ only for sets $S\supseteq e$, which satisfy $|S|\ge d$, so $|\rho_H(S)-\rho_{H'}(S)|\le 1/|S|\le 1/d$ for every nonempty $S\subseteq V$. Taking the maximum over all nonempty $S\subseteq V$ preserves this bound: $|\rho^*(H)-\rho^*(H')|\le 1/d$.
\end{proof}

Algorithm~1 splits the privacy budget evenly between estimating $\rho^*(H)$ and running the vertex-reward selector at a downward-shifted threshold $\lambda$. The shift leaves just enough margin below $\rho^*(H)$ that a true densest set retains positive surplus with high probability despite the vertex noise.

\begin{mdframed}[nobreak=true]
\textbf{Algorithm 1: Private densest induced subhypergraph.}
\par\smallskip
Input: $d$-uniform hypergraph $H=(V,E)$ with $n\ge d\ge2$, privacy parameter $\eps>0$, and failure probability $0<\eta<1$.
\begin{enumerate}[nosep]
\item Compute $r=\rho^*(H)$ internally, and set
\[
 a=\frac{2}{d\eps}\log\frac2\eta,\qquad
 b=\frac{2d}{\eps}\log\frac{2n}{\eta}.
\]
\item Sample $X\sim\Lap(2/(d\eps))$ and set the private threshold $\lambda=r+X-a-2b$.
\item Independently sample $Z_v\sim\Lap(2d/\eps)$ for each $v\in V$.
\item Compute the first maximizer $T\subseteq V$ of $Q_{H,\lambda,Z}$ in \eqref{eq:surplus} under the public lexicographic tie order. Output $T$ if $T\neq\varnothing$, and otherwise output the public singleton $\{1\}$.
\end{enumerate}
\end{mdframed}

\begin{theorem}[Pure privacy and factor-one density approximation]\label{thm:density-upper}
For $n\ge d\ge2$ (if $1\le n<d$, the hypergraph has no hyperedges and returning $\{1\}$ is exact and private), Algorithm~1 is pure $\eps$-hyperedge-DP and returns a nonempty vertex set $\widehat S$ satisfying, with probability at least $1-\eta$,
\begin{equation}\label{eq:density-upper}
 \rho_H(\widehat S)\ge\rho^*(H)
 -\frac4{d\eps}\log\frac2\eta
 -\frac{6d}{\eps}\log\frac{2n}{\eta}.
\end{equation}
Further, Algorithm~1 runs in polynomial time. 
\end{theorem}
\begin{proof}
We first prove the privacy guarantee. By \cref{lem:density-sensitivity,lem:laplace-priv}, releasing $r+X$ with $X\sim\Lap(2/(d\eps))$ is pure $\eps/2$-hyperedge-DP, and therefore so is $\lambda=r+X-a-2b$. Conditioned on any realized value of $\lambda$, Step~4 invokes the exact selector of \cref{cor:selector} with $\cF=2^V$, $c(S)=-\lambda|S|$, and privacy budget $\eps_0=\eps/2$, which is pure $\eps/2$-hyperedge-DP on the full input domain. Adaptive sequential composition (\cref{lem:composition}) implies that the joint release $(\lambda,T)$ is pure $\eps$-hyperedge-DP; discarding $\lambda$ and replacing $T=\varnothing$ by $\{1\}$ is post-processing (\cref{lem:postprocess}).

For the utility guarantee, consider the high-probability event
\[
 \mathcal E=\bigl\{|X|\le a\bigr\}\cap\bigl\{\max_{v\in V}|Z_v|\le b\bigr\}.
\]
By \cref{lem:laplace-tail} and the union bound, $\Pr[|X|>a]=\eta/2$ and $\Pr[\max_{v\in V}|Z_v|>b]\le\eta/2$, so $\Pr[\mathcal E]\ge1-\eta$. On $\mathcal E$, the shifted threshold satisfies
\[
 \rho^*(H)-2a-2b\le\lambda\le\rho^*(H)-2b.
\]
Let $S^*\subseteq V$ be a nonempty set attaining $\rho_H(S^*)=\rho^*(H)$. Because every vertex reward has magnitude at most $b$, the perturbed surplus of $S^*$ is strictly positive:
\[
 Q_{H,\lambda,Z}(S^*)
 =\bigl(\rho^*(H)-\lambda\bigr)|S^*|+\sum_{v\in S^*}Z_v
 \ge (2b-b)|S^*|
 =b|S^*|>0.
\]
Since $Q_{H,\lambda,Z}(\varnothing)=0$, the maximizer $T$ of $Q_{H,\lambda,Z}$ must satisfy $Q_{H,\lambda,Z}(T)\ge Q_{H,\lambda,Z}(S^*)>0$; in particular, $T\neq\varnothing$, so $\widehat S=T$. Rearranging $e_H(T)-\lambda|T|+\sum_{v\in T}Z_v>0$ and dividing by $|T|$ gives
\[
 \rho_H(T)
 >\lambda-\frac{1}{|T|}\sum_{v\in T}Z_v
 \ge\lambda-b
 \ge\rho^*(H)-2a-3b,
\]
which substitutes to \eqref{eq:density-upper}. We defer the argument for the polynomial-time claim to Section~\ref{sec:exact-optimization}.
\end{proof}

\subsection{Exact optimization by maximum closure}\label{sec:exact-optimization}
Because the privacy proof of \cref{thm:shifting} requires an \emph{exact} optimizer with a data-independent tie-breaking rule, we conclude by verifying that both the numerical optimum $\rho^*(H)$ and the lexicographically first maximizer of $Q_{H,\lambda,z}$ can be computed exactly in polynomial time via minimum $s$--$t$ cuts.

\begin{proposition}[Closure and exact density]\label{prop:closure}
For rational $\lambda\in\mathbb Q$ and $z\in\mathbb Q^V$, maximizing $Q_{H,\lambda,z}$ in \eqref{eq:surplus} reduces to a minimum $s$--$t$ cut problem on a directed network with $n+|E|$ nonterminal nodes and $d|E|$ precedence arcs. Moreover, the lexicographically first maximizer can be computed with at most $n+1$ minimum-cut computations, and the numerical optimum $\rho^*(H)$ is computable in polynomial time.
\end{proposition}
\begin{proof}
We establish the three claims in turn, using the standard maximum-weight closure reduction~\cite{Picard76}.

\paragraph{Reduction to minimum $s$--$t$ cut.}
Construct a directed graph on the nonterminal node set $V\cup E$: assign weight $a_v=z_v-\lambda$ to each vertex node $v\in V$, weight $a_e=+1$ to each hyperedge node $e\in E$, and add a directed precedence arc $(e,v)$ from each hyperedge $e$ to each of its endpoints $v\in e$. A node subset $C\subseteq V\cup E$ is \emph{closed} if no precedence arc leaves $C$, meaning that whenever $e\in C$ all vertices of $e$ also belong to $C$. For any fixed vertex portion $S=C\cap V$, the hyperedge nodes that may legally join $C$ are precisely those supported on $S$, and since every hyperedge node has positive weight $+1$, the maximum-weight closed set with vertex portion $S$ includes all such hyperedges and attains weight
\[
 \sum_{x\in C}a_x = e_H(S)+\sum_{v\in S}(z_v-\lambda)=Q_{H,\lambda,z}(S).
\]
Thus maximizing $Q_{H,\lambda,z}(S)$ over $S\subseteq V$ is equivalent to finding a maximum-weight closed set $C\subseteq V\cup E$.

To convert this into a minimum $s$--$t$ cut, add a source $s$ and a sink $t$. For each nonterminal node $x\in V\cup E$, add an arc $(s,x)$ of capacity $a_x$ if $a_x>0$, or an arc $(x,t)$ of capacity $-a_x$ if $a_x<0$; assign every precedence arc capacity $K=1+\sum_{x\in V\cup E}|a_x|$. Because the cut $(\{s\},(V\cup E)\cup\{t\})$ has capacity $\sum_{x:a_x>0}a_x<K$, no minimum cut can sever a precedence arc, so the source side $\{s\}\cup C$ of any minimum cut induces a closed set $C\subseteq V\cup E$. For any closed set $C$, the capacity of the cut $(\{s\}\cup C,(V\cup E\setminus C)\cup\{t\})$ is
\[
 \sum_{\substack{x\notin C\\a_x>0}}a_x+\sum_{\substack{x\in C\\a_x<0}}(-a_x)
 =\sum_{x:a_x>0}a_x-\sum_{x\in C}a_x,
\]
where the first term is independent of $C$. Minimizing cut capacity therefore maximizes $\sum_{x\in C}a_x$, and hence $Q_{H,\lambda,z}(C\cap V)$.

\paragraph{Enforcing lexicographic tie breaking.}
Identify each subset $S\subseteq V$ with its indicator vector $(\ind[1\in S],\ldots,\ind[n\in S])\in\{0,1\}^n$ and fix the lexicographic order on $\{0,1\}^n$ (preferring, say, membership over nonmembership, or vice versa, at each coordinate). First compute the optimal value $Q^*=\max_{S\subseteq V}Q_{H,\lambda,z}(S)$ using one minimum cut. Then iterate over $v=1,\ldots,n$ in order, maintaining a consistent partial assignment of vertices already fixed to lie in or outside the output set. At step $v$, tentatively force $v$ to its preferred side by adding a capacity-$K$ arc $(s,v)$ (to force $v\in S$) or $(v,t)$ (to force $v\notin S$), alongside the capacity-$K$ arcs enforcing all previous decisions. Notice that any vertex assignment admits a valid closed extension (for instance, taking no hyperedge nodes), whose cut crosses no precedence or forcing arcs and therefore still has capacity at most $\sum_x|a_x|<K$. Hence the minimum cut in the constrained network always respects every forced vertex decision and computes the maximum of $Q_{H,\lambda,z}$ subject to them. If this constrained optimum equals $Q^*$, commit $v$ to its preferred side; otherwise, commit $v$ to the opposite side. After $n$ constrained minimum cuts ($n+1$ cuts in total), the committed decisions uniquely determine the lexicographically first maximizer.

\paragraph{Computing the exact optimum density.}
Let $m=|E|$. Because every nonempty subset $S\subseteq V$ has $e_H(S)\in\{0,\ldots,m\}$ and $|S|\in\{1,\ldots,n\}$, the optimal density $\rho^*(H)$ lies in the rational candidate set
\[
 \mathcal Q=\{a/b : 0\le a\le m,\ 1\le b\le n\}
\]
of size at most $(m+1)n$. For any $\lambda\in\mathcal Q$, we have $\rho^*(H)>\lambda$ if and only if $\max_{S\subseteq V}\{e_H(S)-\lambda|S|\}>0$, a predicate decided by one maximum-closure computation with $z=0$. Sorting $\mathcal Q$ and applying binary search finds the exact value of $\rho^*(H)$ in $O(\log(mn))$ minimum-cut computations. All network sizes and rational bit lengths are polynomial in the input size, and these internal calculations release nothing prior to Step~2 of Algorithm~1.
\end{proof}

\begin{remark}[Exactness and threshold privacy]
While \cref{lem:dominating} holds for any public family $\cF$ and set function $c$, polynomial-time exact optimization here relies on choosing $\cF=2^V$ and the linear surplus penalty $c(S)=-\lambda|S|$. Moreover, the shifting privacy guarantee (\cref{thm:shifting}) requires the exact optimizer $f(w_H,Z)$ under a data-independent tie order; replacing Step~4 with an approximate solver does not preserve the proof. Similarly, because $\lambda$ depends on the input hypergraph through $\rho^*(H)$, privatizing the threshold separately in Step~2 is essential.
\end{remark}

\section{Discussion and open problems}\label{sec:discussion}
Both of our lower bounds hold for $(\eps,\delta)$-DP with polynomially small $\delta$ (including $\delta=0$), whereas the matching upper bounds (including our densest-subgraph algorithm and the exponential-mechanism benchmark for correlation clustering) satisfy pure $(\eps,0)$-DP. Within these regimes, relaxing from pure to approximate privacy therefore does not reduce the minimax additive error. As summarized in \cref{tab:results}, \cref{cor:density-asymptotic,thm:density-upper} pin down the exact efficient error for fixed-rank densest subgraph as $\Theta(\log n/\eps)$ at constant confidence with no multiplicative loss, matching the logarithmic factor itself; for correlation clustering, \cref{cor:cc-asymptotic,cor:cc-benchmark} settle the information-theoretic scale at $\Theta(n\log n/\eps)$, already on optimum-zero inputs.

\begin{table}[h]
\centering\small
\begin{tabular}{@{}>{\raggedright\arraybackslash}p{.23\linewidth}>{\raggedright\arraybackslash}p{.33\linewidth}>{\raggedright\arraybackslash}p{.35\linewidth}@{}}
\toprule
Problem & Lower bound in this paper & Complementary upper bound\\
\midrule
CC; unrestricted computation
& $\Omega(n\log n/\eps)$ under $(\eps,\delta)$-DP, $0\le\delta\le n^{-2}$; already at $\OPT=0$
& Pure DP, factor $1$, additive $O(n\log n/\eps)$; standard exponential mechanism\\[5pt]
CC; polynomial time
& Same obstruction, in particular for $\delta=n^{-10}$
& Approximate DP, factor $1.387$, additive $\widetilde O_\eps(n)$~\cite{EKKLLMPTXZ26}\\[5pt]
DSG; polynomial time
& $\Omega(\log n/\eps)$ under $(\eps,\delta)$-DP, $0\le\delta\le n^{-2}$, for every fixed factor
& Pure DP, factor $1$, additive $O(\log n/\eps)$; this paper, applying~\cite{CDFZ26}\\
\bottomrule
\end{tabular}
\caption{Constant-success guarantees for fixed $0<\eps\le1$. Both lower bounds also hold in expectation and include pure privacy. Matching logarithmic factors are established for information-theoretic CC and efficient DSG; the cited efficient CC guarantee suppresses additional polylogarithmic factors.}
\label{tab:results}
\end{table}


\paragraph{Scope and open problems.}
Our results leave three natural directions for future work:
\begin{itemize}[nosep]
\item \emph{Efficient pure-private correlation clustering at the exact logarithmic scale.} The polynomial-time mechanism of Eli\'a\v{s} et al.~\cite{EKKLLMPTXZ26} achieves $(\eps,n^{-10})$-DP with multiplicative factor $1.387$ and additive error $\widetilde O_\eps(n)$, matching \cref{cor:cc-asymptotic} up to polylogarithmic factors for fixed $\eps$.\footnote{Their reduction relies on a unit-bounded cut release together with a disagreement representation relative to a private baseline partition. Consequently, sharper mixed-error cut-release guarantees (such as the $O(n\log n/(\eps\gamma))$ bound of Liu and Meng~\cite{LM26}) do not directly imply an improved correlation-clustering upper bound without a separate transfer theorem controlling optimum-zero cost and output-weight constraints.} Removing the extra polylogarithmic factors or upgrading to pure DP remains open.
\item \emph{Constant-$\delta$ privacy and failure-probability dependence.} Both lower bounds require polynomially small $\delta$ so that the group-privacy term $\delta H_q(\eps)$ (retained explicitly in \cref{thm:cc-expectation,thm:cc-success,thm:density-finite}) vanishes; determining whether the logarithmic barriers persist at constant $\delta$ is open. Likewise, while \cref{thm:density-upper} gives an explicit $O(\log(n/\eta)/\eps)$ guarantee for arbitrary failure probability $\eta$, our lower bounds target constant confidence and do not settle the sharp dependence on $\eta$.
\item \emph{Correlation clustering with a bounded number of clusters.} Our hard instances use $b=\Theta(\eps n/\log n)$ planted clusters growing with $n$. It remains open whether the same $\Omega(n\log n/\eps)$ additive barrier holds when both the feasible partitions and the benchmark optimum are restricted to a fixed constant number of clusters.
\end{itemize}
\clearpage

\phantomsection
\addcontentsline{toc}{section}{Bibliography}
{\footnotesize
\bibliographystyle{amsalpha}
\bibliography{privacy}
}

\end{document}